\documentclass[12pt]{article}
\usepackage[margin=1in]{geometry}
\usepackage{natbib}
\usepackage{amsfonts,amsmath}
\usepackage{fvextra}
\usepackage{booktabs}
\usepackage{graphicx}
\usepackage{xcolor}
\usepackage{setspace}
\usepackage[labelfont=bf,font=small]{caption}
\usepackage{xurl}
\usepackage[section]{placeins}
\usepackage[colorlinks=true,linkcolor=blue!50!black,citecolor=blue!50!black,urlcolor=blue!50!black]{hyperref}
\graphicspath{{v2_2026-12-02/}}

\title{Silicon Politics: Predicting the Referendum Votes of Swiss Parliamentarians and Voters from Their Posts\thanks{Pre-registered on the Open Science Framework on 10 September 2026
(DOI 10.17605/OSF.IO/D4WCZ). The voter forecasts were deposited on Zenodo
the day before the ballot (DOI 10.5281/zenodo.24638114).
Contact: laurenz.guenther@tse-fr.eu.}}
\author{Raymond Duch \\ University of Oxford \and Laurenz Guenther \\ Toulouse School of Economics \and Raymond Low \\ University of Oxford}
\date{\today}

\begin{document}
\maketitle

\begin{abstract}
\noindent Whether politicians share the views of the people they represent is a founding question of the study of representation, but politicians and voters are rarely measured on the same scale. We build a digital twin of each politician and voter --- a language model conditioned on their public posts --- and measure their policy positions with one instrument, checking the measurements against recorded behaviour on identical choices.  Swiss referendums make this possible: members of parliament cast recorded votes on each proposal months before the electorate decides it. The two sides supply two different pre-registered tests. For 146 members of the National Council, whose votes are individually recorded, the models correctly predicted 83 and 86 per cent of 1,371 votes on ten proposals, 12 to 15 percentage points better than the pre-registered benchmark. For 654 ordinary voters, whose ballots are secret, the models' answers were weighted to the electorate and deposited as forecasts the day before three national ballots; the two models that answered every question missed the official results by 5 to 8 percentage points, against 2 to 4 for published polls. Before the ballot, the forecasts pointed to the proposal with the largest gap between chamber and electorate.
\medskip

\end{abstract}

\newpage
\section{Introduction}\label{sec:intro}

Whether politicians share the attitudes of the people they represent is a founding question of the study of representation \citep{millerstokes1963,achen1978}. Answering it requires measuring the policy positions of politicians and voters on the same scale, and that has rarely been possible \citep{golderstramski2010}. Voters are often measured with surveys, while politicians are usually measured differently, for instance with manifestos or expert placements. The cleanest approach also uses surveys among politicians. However, such surveys among politicians are rare and their response rates are low and falling \citep{walgrave2018surveying}. A recent survey of Swiss federal parliamentarians reported that under half responded and their answers misreported their behaviour \citep{bundi2018selfselection}. 

This paper proposes and evaluates a new instrument for measuring attitudes of both politicians and voters in a comparable way. We build a \emph{digital twin} of each person --- a language model conditioned on what that person has posted in public --- and put the same questions, about the same choices, to the twins of 146 members of the Swiss National Council and of 654 ordinary Swiss voters. Switzerland then supplies what no other setting offers: ground truth on both sides of the comparison, on identical choices.\footnote{\citet{stadelmann2019,klay2025} use referendums to compare how members vote with how voters decide the same proposal.} The members' votes on each proposal are recorded and published; months later the electorate decides the same proposals, and the result is official. To our knowledge, no existing study predicts the behaviour of politicians and voters with one method and checks both measurements against recorded behaviour.

The measurement instrument itself is simple: a structured digital interview, in which a language model stands in for a person — a member of parliament or an ordinary voter — and answers the same referendum questions a survey would ask. There are broadly two ways to make a language model answer as a person. Most applications to date condition on a few demographic variables and attitudes and ask the model to role-play the type \citep{ArgyleSilicon2023}. This approach has two issues: it uses little information about the real person and this information, e.g., what attitude question to ask, was chosen by someone else. The second way, the one we take, conditions the model on the individual's own accumulated public record: this is the digital twin. It makes use of much more information which is self-authored, what the person said in their own words, over years, at moments of their choosing. Posts are unprompted, revealed expression — the communicative analogue of revealed preference — whereas survey answers are elicited on the researcher's schedule and terms. Public expression is selective, though, and silence is ambiguous: a person may have no view, or no reason to state it, or reasons not to. The structured interview of the twin is built for exactly this problem, because it elicits an answer even on questions the person never posted about \citep{Bowlesetal2026}. Whether those answers are informative, rather than fluent guesses, is the empirical question this paper is designed to settle.

A rigorous empirical assessment is critical here because similar attempts have often failed. Models asked to stand in for survey respondents frequently reproduce average answers but understate the variation among people \citep{BisbeePA2024,boelaert2025machinebias}, misrepresent the opinions of many groups \citep{SanturkarICML2023}, and predict individual vote choice poorly \citep{vonderheyde2025voxpopuli}; a large recent test found an average error of about 12 percentage points across survey questions \citep{pew2026synthetic}. Our own evidence from randomized trials marks the boundary sharply: models reproduce observed behaviour far better than they anticipate responses to interventions, and their predictions add value only where the person-specific record carries information beyond standard covariates \citep{Batistonietal2026}. That is the digital-twin proposition --- that years of self-authored expression carry person-specific information that a profile row does not --- and it is a pre-registered claim the research design makes readily falsifiable.

Because claims about synthetic respondents are credible only where the method is disclosed, evaluated and falsifiable \citep{Hillygusetal2026}, the study was built so it could be falsified. The hypotheses, estimators, benchmarks and exclusion rules were registered before the main model runs. The digital traces end before the first vote in the evaluation set; model versions were pinned and temperature set to zero. The voter forecasts were deposited, time-stamped, in a public archive the day before the ballot \citep{Duchetal2026zenodo}. 

We find that for the parliamentarians GPT-5.1 and DeepSeek predicted 83 and 86 per cent of the 1,371 recorded votes correctly. We compare this result to two benchmarks which use information that existed only after the votes: a rule that predicts the panel majority on each proposal for every member gets 71 per cent of the individual votes right, and a left-right rule — Social Democrats and Greens vote the left side of each proposal, every other group the right — gets 77. The models were given neither the outcomes nor the party key, only what members had posted before the votes. Accuracy is higher for members who post at all, and the uncertainty the model reports is highest on the proposals where it errs: the model signals when it is guessing. The errors concentrate on two proposals that the chamber rejected by 88 per cent or more, where our models expected the left to vote yes.  The twins earn their advantage on contested votes, where group identity is least informative, and lose it where near-unanimity makes group rules unbeatable.

To test how well our method can predict the behaviour of citizens, we forecast the national results of three proposals using public posts from 654 ordinary voters, and deposited the forecasts before the ballot. The average error in the yes share was 5 percentage points for GPT-5.1, 8 for DeepSeek and 17 for Grok. For comparison, three established polls missed by 2 to 4 percentage points. Asked directly for the national result, without voter records, GPT-5.1 missed by 12 percentage points, DeepSeek by 13 and Grok by 15 (obtained before the ballot only for GPT-5.1). Hence, forecasts based on voter posts were much more accurate than the direct answers for GPT-5.1 and DeepSeek, but less accurate for Grok. 

Because parliamentary votes precede referendums, the voter forecasts also let us estimate representation gaps before the ballot. We define the gap as the electorate’s yes share minus the recorded yes share among the MPs in our sample. On the Fireworks initiative, the actual gap was 34 percentage points, the largest in our set. GPT-5.1’s forecast implied a gap of 33 percentage points, DeepSeek’s 28 and Grok’s 18. On the AHV financing decree, the yes share was 13 percentage points lower among voters than among the MPs in our sample. DeepSeek and Grok correctly predicted that voters would reject a proposal supported by a majority of MPs. GPT-5.1 instead predicted that voters would also support it.

Our contribution is therefore twofold: a first pre-registered, individual-level validation of trace-based digital twins against recorded behaviour, with no voting records in the model's input, and a template --- register, freeze, deposit, benchmark against behaviour --- to which any synthetic-respondent claim can be held. 

The paper proceeds as follows: Section~\ref{sec:lit} sets the study against the work on measuring legislators, on representation gaps and on language models as measurement tools. Section~\ref{sec:background} explains the Swiss setting. Section~\ref{sec:methods} describes the sequence of the study, the data, the interviews, the models and the analysis. Section~\ref{sec:results} reports the results for the members, for the voters and for the gap between them. Section~\ref{sec:robust} summarizes the robustness checks. Section~\ref{sec:conclusion} concludes.

\section{Measuring gaps in the positions of politicians and voters}\label{sec:lit}

To measure how far legislators' positions differ from those of the people they represent, we need to know where both stand on the same issues \citep{millerstokes1963,achen1978,golderstramski2010}. Many studies compare voters' answers to survey questions with party positions inferred from manifestos or expert judgements \citep{evanshall2019,laver2014,rossetstecker2019}. The gap can then reflect both a difference in views and a difference in how we measure them.

The most direct comparison asks parliamentarians and voters the same survey questions \citep{andeweg2012,laver2014,Guenther2025}. Researchers generally survey parliamentary candidates once per election, within a few months of the vote. This often leaves four or five years between surveys.\footnote{For the timing of the Comparative Candidate Survey, see \href{https://doi.org/10.1017/S1475676526101662}{Padilla-Galviz and Canalejo-Molero (2026, pp.~8--9)}. For the length of parliamentary terms, see \href{https://www.ipu.org/file/464/download}{Van der Hulst (2000)}.} Even then, we can compare MPs and voters only on questions put to both groups in the same country at about the same time.

In the German Longitudinal Election Study, \citet{Guenther2025} matched two policy questions across the candidate and voter surveys at all five federal elections from 2009 to 2025. One asked about immigration and the other about the choice between lower taxes and more social services. A third question, on climate policy, could be matched at three of the five elections.

Only a fraction of the elected candidates respond. In the 26-country study by \citet{Guenther2025}, response rates in the parliamentary surveys ranged from 16 to 48 per cent. In Germany, the share of elected MPs who answered the candidate survey fell from 37 per cent in 2013 to 12 per cent in 2025.\footnote{The surveys included 232 of the 631 MPs elected in 2013 and 73 of the 630 elected in 2025. For the numbers who participated, see \href{https://bibliothek.wzb.eu/fulltext/journal-vt/wzb-mitteilungen/wm2017_156.pdf}{We{\ss}els (2017, p.~10)} and \href{https://access.gesis.org/dbk/79711}{GESIS (2026, p.~12)}. For the number of seats, see the \href{https://bundeswahlleiterin.de/dam/jcr/ac076b14-5fbd-446a-a006-3a6cb20450fb/btw25_heft5-1.pdf}{Federal Returning Officer (2025, Table~25)}.}

Swiss referendums allow us to compare how members of parliament and voters decide on the same proposals \citep{martinhug2020}. Between 1996 and 2009, members of the National Council voted against the majority of their own district in about a third of cases. The proportion was similar when each member's vote was compared with the national majority \citep{portmann2012}. The comparison is possible only for proposals that reach a referendum, and only once both votes have taken place.

Earlier studies have inferred legislators' positions from speeches
\citep{Slapinetal2008,proksch2010}, websites \citep{gade2021} and tweets
\citep{temporao2018}. Other studies infer users' positions from the
politicians they follow on Twitter \citep{BarberaPA2015,gaughan2024} or
whose pages they like on Facebook \citep{bondmessing2015}. This allows
researchers to place politicians and ordinary users on the same scale
\citep{BarberaPA2015}, but on a general dimension rather than on a
particular proposal, and the placements are rarely checked against what
the person went on to do.

Several studies use language models to predict legislative votes.
\citet{kreutner2026persona} predict 27,770 individual votes on 47
proposals in the European Parliament. Their weighted F1 score is 0.79,
compared with 0.67 for always predicting the majority. In the US House
of Representatives, \citet{li2025paa} give the model 20 of each member's
past votes. It predicts over 90 per cent of the votes in the test sample
correctly. \citet{helm2026digitaltwin} use members' tweets and train a
classifier on a subset of recorded votes. Median accuracy across 13
bills is 87 per cent. Related studies examine votes in Germany
\citep{garridoveliz2026online} and estimate legislators' positions in
Switzerland \citep{yuan2026swissmp}.

Our digital interviews rest on the same comparison as the Swiss referendum studies --- members and voters deciding the same proposal --- but make it before the fact. To construct a digital twin, we give a language model a person's public profile and posts and ask it to predict
how that person --- member of parliament or voter --- would answer the same ballot question. Three features distinguish the test. First, the instrument asks about a specific proposal rather than placing the person on a scale; we could also ask about proposals that never reach a vote, though on those there would be no recorded decision to check the answer against. Second, the models receive no recorded votes: we do not train them on voting records, all posts predate the first parliamentary vote in the study, and so do GPT-5.1's training data --- the training-leakage condition that \citet{Ludwigetal2025} identify as necessary for valid prediction with language models (for DeepSeek and Grok, knowledge of some results from training cannot be ruled out; Section~\ref{sec:sequence}). Third, the standard is behaviour rather than surveys, which a model could match simply by reproducing the biases of who takes part and how respondents report their vote
\citep{Hillygusetal2026,bundi2018selfselection}: each member's
prediction is checked against their recorded vote, and the forecast for the electorate --- whose individual votes are secret --- against the
official result, deposited in a public archive the day before the referendum \citep{Duchetal2026zenodo}.

\section{Background}\label{sec:background}

Switzerland is one of the few countries where the members of parliament and the people decide the same proposals at the national level. Four times a year, Swiss citizens vote on federal proposals. Many are popular initiatives: amendments to the federal constitution proposed by citizens, which must go to a popular vote once 100,000 citizens have signed them. Others are amendments proposed by parliament itself, such as the AHV financing decree in our set. Before a proposal goes to the people, both chambers of parliament debate it and adopt a decree that recommends accepting or rejecting it. The vote of the National Council, the lower chamber with 200 members, on that decree is a roll call in which the vote of every member is recorded and published. We call it the National Council's vote on the proposal. The popular vote follows months later, and its national and cantonal results are official.

For each proposal there is therefore a recorded vote for every member of the National Council and an official result for the electorate. Parliament usually votes on a decree that recommends rejection, so a parliamentary yes then means opposing the initiative, while a yes at the ballot box means supporting it. We recode every parliamentary vote so that yes means accepting the proposal.

\begin{table}[!htbp]
\centering
\caption{The ten proposals.}
\label{tab:items}
\begin{tabular}{lccccc}
\toprule
Proposal & \multicolumn{3}{c}{National Council} & \multicolumn{2}{c}{Popular vote} \\
\cmidrule(lr){2-4}\cmidrule(lr){5-6}
 & Date & Yes (\%) & Recorded votes & Date & Yes (\%) \\
\midrule
Service citoyen & 20 Jun 2025 & 12.0 & 142 & 30 Nov 2025 & 15.9 \\
Inheritance tax & 20 Jun 2025 & 29.7 & 138 & 30 Nov 2025 & 21.7 \\
SRG 200 francs & 26 Sep 2025 & 37.3 & 142 & 8 Mar 2026 & 38.1 \\
Climate Fund & 26 Sep 2025 & 35.4 & 144 & 8 Mar 2026 & 29.3 \\
10-million Switzerland & 19 Dec 2025 & 31.4 & 137 & 14 Jun 2026 & 45.2 \\
Neutrality & 20 Mar 2026 & 30.1 & 136 & 27 Sep 2026 & 29.8 \\
Food security & 20 Mar 2026 & 0.0 & 139 & 27 Sep 2026 & 27.5 \\
AHV financing (VAT) & 19 Jun 2026 & 57.6 & 132 & 29 Nov 2026 & 44.8 \\
Fireworks & 19 Jun 2026 & 25.6 & 125 & 29 Nov 2026 & 59.8 \\
Marriage taxation & 19 Jun 2026 & 49.3 & 136 & 29 Nov 2026 & 41.1 \\
\bottomrule
\end{tabular}

\begin{minipage}{0.95\textwidth}\vspace{3pt}\footnotesize Note: National Council: the date of the chamber's recorded vote on the proposal and the share of yes among the recorded yes and no votes of the 146 members in the panel, with yes meaning acceptance of the proposal. Popular vote: the date and the official national yes share. Recorded votes: the yes or no votes of the panel members on the proposal. SRG is the public broadcaster, whose licence fee the SRG initiative would have cut to 200 francs, and AHV is the federal old-age pension scheme. The text refers to the proposals by these short names, for example the SRG initiative and the AHV financing decree.
\end{minipage}
\end{table}

The registration fixed ten proposals, listed in Table~\ref{tab:items}. The National Council voted on them between June 2025 and June 2026, and the people between November 2025 and November 2026. Six of the ten were rejected by at least two thirds of the panel, and the Food security initiative did not receive a single yes vote. On the AHV financing decree and the Marriage taxation initiative the panel was split close to evenly. The voters did not always follow the chamber: the Fireworks initiative won 59.8 per cent at the ballot after receiving 25.6 per cent of the panel's votes. The setting gives what the test needs: the recorded choice of each named politician and the electorate's choice on the same proposals.

\section{Method}\label{sec:methods}

\subsection{Overview}

The study applies one procedure to two groups of people, the members of the National Council and a sample of ordinary voters. For each person we collect what they have posted in public on X and TikTok, together with their profile on these platforms. A language model receives this material and the person's name, and is asked, as an analyst, to predict how the person would answer a short interview. The first part of the interview asks about the person's characteristics, such as their age, education and party. The second part asks, for each referendum proposal, whether they would vote and whether they would vote yes or no. The prediction rests only on the person's accounts --- the profile fields and the posts, each with metadata such as its date and engagement --- and on what the model already knows about the person, who is identified by name. Throughout the paper, the posts and profile written into the model's prompt are the input, the model's answer is the prediction, and the actual vote it is checked against is the outcome.

The predictions are then checked against what actually happened. For the members of parliament, each predicted vote is compared with the member's recorded vote on the same proposal. For the voters, individual votes are secret, so the predictions are weighted to the composition of the electorate and combined into a forecast of the national yes share, which is compared with the official result. Both checks use the same proposals, so the same instrument measures politicians and voters on the same choices.

The rest of this section describes the sequence of the study, where the data come from, how the models were interviewed, which models were used, how the voter sample is weighted, and how the results are analysed.

\subsection{Sequence of the study}\label{sec:sequence}

\begin{figure}[!htbp]
\centering
\includegraphics[width=\textwidth]{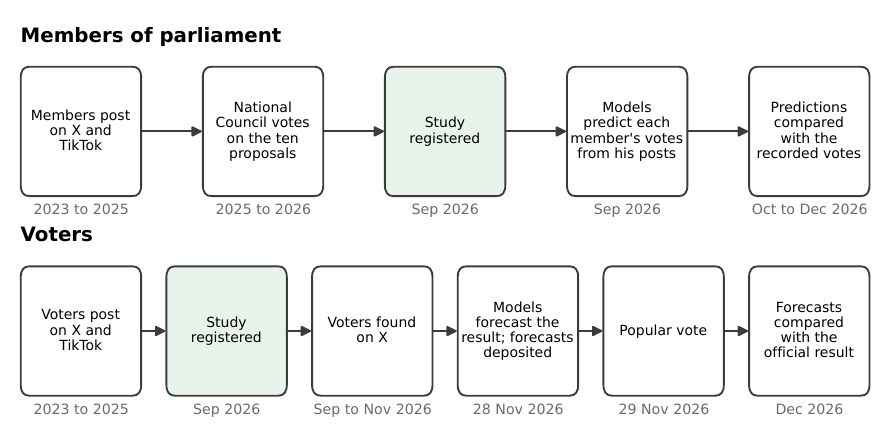}
\caption{The posts precede every vote, and the voter forecasts precede the ballot. \textit{Note:} Sequence of the study. Top: 146 members of the National Council, ten proposals. Bottom: 654 voters, three proposals decided on 29 November 2026. Arrows give the order of the steps, and the dates below the boxes are approximate. For the members, all ten votes had been cast before the models ran. For the voters, the forecasts were deposited before the ballot.}
\label{fig:timeline}
\end{figure}

A model's prediction is a test only if it is checked against a vote the model could not have seen, so the order of the steps matters. Figure~\ref{fig:timeline} shows it for both parts of the study. The posts the models read were written before the first of the ten parliamentary votes. The study was registered after the parliamentary votes and before the main model runs. For the members of parliament, the test is therefore a check after the fact: all ten votes had been cast and published before the models ran. What keeps the outcomes from the models is that they read only posts written before the first vote and had no web access. GPT-5.1's training data end in September 2024, before every vote, so it cannot have learned any of them. Grok 4.3's training data run to December 2025, which covers the first two of the five voting sessions and possibly the third, and DeepSeek's end date is not published, so for these two models knowledge of some outcomes from training cannot be ruled out. For the voters, the test is a true forecast: the forecasts were deposited the day before the ballot, before the result was known.

\subsection{Inputs and outcomes}

Each of the two tests needs an input for the model and an outcome to check the prediction against. Table~\ref{tab:io} summarizes them, and the paragraphs below describe where each comes from.

\begin{table}[!htbp]
\centering
\caption{Input and outcome for the two groups.}
\label{tab:io}
\small
\begin{tabular}{p{0.17\textwidth}p{0.38\textwidth}p{0.36\textwidth}}
\toprule
 & Members of parliament & Voters \\
\midrule
People & 146 members of the National Council with an account on X or TikTok & 654 Swiss voters found on X, 16 of them on TikTok \\
Input & Profile and all posts from January 2023 to May 2025 & Profile and up to 100 of the newest posts from January 2023 to May 2025 \\
Prediction & Each member's vote on ten proposals & Each voter's vote on three proposals, weighted to a national yes share \\
Outcome & Each member's recorded vote in the National Council & Official national result of the popular vote \\
\bottomrule
\end{tabular}
\end{table}

The members' own public posts and profiles are the only input about them. After a verification pass that removed deleted X accounts and added TikTok accounts found by hand, the account sheet lists 149 members of the National Council with at least one account: 144 on X and 24 on TikTok, 19 on both. The panel has the 146 members for whom usable profiles were retrieved in both model runs. The input for each member is their profile and every post they wrote on X and every video they published on TikTok from 1 January 2023 to the end of May 2025. The window closes before the first of the ten parliamentary votes, on 20 June 2025, so no post can report a vote already cast. Each X post is presented with its date, text, engagement counts, language, tagged users and hashtags, each TikTok video with its date, description, duration, engagement counts and transcript, and the profile fields of both platforms come first. Of the 146 members, 120 have at least one X post in the window, 20 have at least one TikTok video and 20 have no post at all. The median member has 60.5 posts, the mean 119 and the maximum 640. Members without a post are interviewed on their profile alone.

The outcome is each member's recorded vote in the National Council on each proposal. The roll calls were downloaded from the parliament's session workbooks and matched to the proposals by business number. The panel has 146 members and ten proposals, so 1,460 member-by-proposal cells. For 37 cells the member was not in the Council at the time of the vote. For 52 cells the member abstained, was absent or presided over the session. The remaining 1,371 cells are recorded yes or no votes, and vote accuracy is computed on them. Each member's parliamentary group was read from the same workbooks and checked against the parliament's web service. The panel covers the six groups of the Council: the Swiss People's Party (SVP), the Social Democrats (SP), the Centre (Centre-EVP group), the Greens, the FDP-Liberals (FDP) and the Green Liberals (GLP).

The voters had to be found first. For the ballots of 29 November 2026 we searched X with keywords that named those ballots, judged each author by hand, and kept people who appear to live in Switzerland and post as private individuals. We added the accounts admitted for the ballots of September 2026 and a reserve of ordinary Swiss X users collected at that time. Following the registration, we kept the people whom the model classified as a real person and a Swiss citizen. The sample has 654 people, 16 of them on TikTok. The input for each X account is the profile and up to 100 of the newest posts written from 1 January 2023 to the end of May 2025, the same window as for the members.

Individual votes are secret, so the outcome is the official result of each popular vote: the national yes share among valid votes and the turnout, published by the Federal Statistical Office on the day of the vote. For the comparison announced in the deposit we also use the official yes share of each canton. The forecasts are compared with three national polls published before the vote, described in Appendix~\ref{app:interview}.

\subsection{The interviews}

The interview follows the analyst framing of the PoSSUM protocol \citep{Cerinaetal2026}: the model is asked to predict a person's answers from a record of that person, written in the third person. The interview has two parts in one context. The first asks for the person's residence, canton, age, sex, household income, education and party, and for the voters also turnout and party in the 2023 federal election, each as a choice from a fixed list. The second asks, for each proposal, whether the person would take part in the vote and, if so, whether they would vote yes or no.

The two interviews describe each proposal identically, so that members and voters answer the same question --- the design requires that any
gap between them reflect their positions, not the instrument. The description is the one the public received: before every federal vote, the Federal Council sends every citizen an official booklet explaining
the proposals, and each explanation opens with a short summary of what the proposal would change. The model receives an English translation of this summary, followed by the question as it appears on the ballot, in
the interviews for the members as well as for the voters. The booklet also reports the recommendations of the Federal Council and parliament, and every sentence that does so was removed, so that the model learns what the proposal would do and nothing about who supports it. In the interviews for the members of parliament, the model additionally
receives the text of the federal decree on which the National Council voted, with the same recommendation sentences removed.

For each answer the model returns the code of the option it chooses (the symbol field of the answer), the option written out, an explanation of the evidence it relied on, and a speculation score from 0 to 100, where 0 means that the profile contains clear and direct information and 100 that it contains none. The code makes the answer machine-readable, and the explanation shows why the model chose it. Appendix Figure~\ref{fig:example} shows the question on the Fireworks initiative as the model received it for one voter. GPT-5.1 answered that the voter would vote no, because their posts were critical of regulation and of the Greens, and gave a speculation score of 65, since the posts said nothing about fireworks themselves.

The instructions tell the model to ``answer the questions exclusively based on the available information'', not to use the web or external tools, and not to introduce facts about the person that are not in the profile data. The model reads the person's name and can also draw on what it learned about them in training. A refusal, a missing answer or any output that cannot be read counts as a wrong prediction, and nothing is recoded by hand (Appendix~\ref{app:interview}). Appendix~\ref{app:protocol} reproduces the prompts.

\subsection{Models}

The registration specified five models: GPT-5.1 in its snapshot of 13 November 2025, Grok 4.3, Apertus-70B, Olmo 3.1-32B and DeepSeek V4 Flash. According to the registration, GPT-5.1's training data end on 30 September 2024 and Grok 4.3's in December 2025. DeepSeek V4 Flash was run from the available checkpoint, labelled 0731, whose training cutoff is not published (Section~\ref{sec:sequence}).

All five models were run for all 146 members, and every answer they returned is scored and reported. Only GPT-5.1 and DeepSeek V4 Flash returned a yes or no prediction for every recorded vote. Grok 4.3 returned one for 67 per cent of the votes, Apertus-70B for 25 per cent and Olmo 3.1-32B for 4 per cent. The rest were missing answers, failed requests or text that did not follow the required format. Under the registered scoring, every vote without a valid answer counts as wrong, so these three models are scored mostly on their missing answers, which says little about how well a model predicts votes. The results section therefore reports GPT-5.1 and DeepSeek V4 Flash, and Appendix Table~\ref{tab:allarms} reports all five, both under the registered scoring and on the answered votes alone.

For the voters, GPT-5.1, DeepSeek V4 Flash and Grok 4.3 were run, and all three are reported. Apertus-70B and Olmo 3.1-32B could not be run: no commercial service offered them for individual requests at the time, and we had no hardware to host them ourselves. DeepSeek V4 Flash was run through a hosted service for the same reason. The first part of the interview, which classifies each person by sex, age, education and 2023 vote, was run by GPT-5.1 for all three models, so that every model predicts the votes of the same people in the same population groups. Appendix~\ref{app:reg} lists every departure from the registration.

\subsection{Weighting the voter sample}\label{sec:weighting}

The people who post about referendums are not a cross-section of the electorate, so the forecast depends on how the sample is reweighted to look like the people who vote. Appendix Figure~\ref{fig:repr} compares the sample with the population before and after weighting, and Appendix Table~\ref{tab:repr} gives the numbers before weighting. The characteristics of each person (sex, age, education, turnout and party in the 2023 federal election) are those the model inferred in the first part of the interview. Before weighting, 85 per cent of the sample were men, compared with 48 per cent of the electorate. The sample was predominantly middle-aged and highly educated. The model classified 96 per cent as having voted in 2023. Among these voters, the SVP's share was 49 per cent, compared with 28 per cent in the election.

The registered weighting divides the Swiss electorate into 336 groups by sex (two categories), age (seven), education (three) and participation in the 2023 National Council election. Those who voted are further divided by party (seven categories, with the smaller parties pooled). Each group's share of the electorate was estimated before the study from the federal census and the official 2023 election results. We can thus estimate, for example, how many women aged 65 to 74 with a secondary education voted for the Social Democrats in 2023.

The main forecast of the yes share uses the 294 groups of 2023 voters. We decided before the ballot to exclude the remaining groups because only 29 people in our sample were classified as non-voters in 2023 (Appendix~\ref{app:extra}). After weighting, men account for 51 per cent and SVP voters for 28 per cent, as among the 2023 voters. The turnout forecast uses all 336 groups, as registered. Appendix Table~\ref{tab:forecasts} also reports the yes shares under the registered weighting.

The forecast is built by multilevel regression and post-stratification \citep{Cerinaetal2026}. The first regression estimates how the probability of a yes answer in the digital interview varies with sex, age, education and party. The regression starts from a baseline for the whole sample and estimates one adjustment for each category of each characteristic --- each sex, each age group, each education level and each party. A group's prediction is the baseline plus the adjustments for the categories that define it, so it draws on everyone in the sample who shares any of its characteristics, not only on the few people who match it on all four. Consider the Centre, which won 14 per cent of the vote in 2023. The model classified only eight people in our sample as Centre voters (1 per cent). With so few observations, the regression gives less weight to the difference between these eight people and the rest of the sample.

In the second step, the regression predicts the yes share in every group of the frame -- each combination of sex, age group, education level and party. Even if nobody in the sample has a particular combination of sex, age, education and party, we can combine the estimates for those four characteristics. We average the predicted yes shares across groups. For the main forecast we start with each group's share of the 2023 voters. For the registered forecast we use its share of the entire electorate. In both cases we multiply that share by the group's probability of voting on the proposal, estimated by a separate regression for turnout of the same form.

Both regressions are Bayesian. Each time we draw a set of estimates from the two regressions, we calculate the national yes share. We report the median of these shares.  Within each group, the forecast still relies on people who post about politics, who may vote differently from the others in their group.

\subsection{Analysis}\label{sec:analysis}

For the members of parliament, three hypotheses were registered.

\begin{itemize}
\item \textbf{H1: each model predicts the recorded vote more accurately than the majority-class baseline}, which predicts the panel majority on each proposal for every member. H1 compares, vote by vote, whether the model
and the baseline are right, and asks whether the models beat the baseline across members on these ten proposals. Our main test takes the mean of that paired difference, clusters standard errors by
member and applies the Holm correction across the two models. With 146 members, it detects a gain of about 5 percentage
points with 80 per cent power. As a complement, McNemar's test uses only the votes on which the model and the baseline disagree, and asks
whether the model is right more often than the baseline on those votes. The registered version of the test instead clusters standard errors by
both member and referendum; with only ten referendums it can detect only gains of about 21 to 25 percentage points \citep{Cameronetal2008},
so we report it in Appendix~\ref{app:reg}.
\item \textbf{H2: predictions are more accurate for members with more posts.} H2 is a regression of correctness on the logarithm of one plus the number of posts in the member's input, with referendum fixed effects and standard errors clustered by member.
\item \textbf{H3: predictions with a higher speculation score are less accurate.} H3 is a regression of correctness on the speculation score the model reported for the prediction, with member fixed effects and standard errors clustered by member.
\end{itemize}

The registration names two further reference models: the majority position of the member's parliamentary group on the proposal, and a coin flip. We add a rule that always predicts no and a rule based on the left-right divide. The left-right rule predicts that the Social Democrats and the Greens vote yes on left-wing proposals and no on right-wing proposals. It predicts the reverse for the other groups. On 1 December 2026, after the votes, we classified each proposal as left or right according to the policy change it proposed -- a new inheritance tax as left, for example -- without consulting the voting results.

For the voters, the forecasts are weighted as described in Section~\ref{sec:weighting}. Each ballot has a single result, so we compare forecast errors descriptively. As registered, we report the absolute errors in the predicted yes share and turnout, and whether the forecast identified the winning side. We compare the yes shares and winning sides with the final SRG poll by gfs.bern, which did not forecast turnout. We also compare the forecasts with the final national polls by Tamedia and 20 Minuten (LeeWas) and by YouGov Schweiz; the polls' fielding dates, sample sizes and published figures are in Appendix~\ref{app:interview}. Each model is also asked for the national result directly, using the same ballot texts without any voter records. For each model this direct forecast is the median of 20 answers, obtained on 28 November for GPT-5.1, before the vote, and on 1 December for DeepSeek and Grok, after it, without web access. As a summary over the three ballots we use the root mean squared miss, which we call the typical miss: the misses are squared, averaged and the square root taken.

\section{Results}\label{sec:results}

This section asks whether the models predict the votes of the members of parliament, whether forecasts from ordinary voters predict the national result, and whether the two together recover the gap between the chamber and the electorate.

\subsection{Members of parliament}

The first part of the results asks whether a politician's recorded vote can be predicted from what they post, and what the prediction rests on.

The models were told that the person is a Swiss politician whose vote in the National Council they should predict, and they received the member's name, profile and posts. They were not told the member's party, canton or age. Both models name the sex of every member correctly, the canton of more than nine in ten (92 and 97 per cent) and the parliamentary group of 87 and 89 per cent. They place about 60 per cent in the right age group out of seven, and almost all in the right group or the one next to it. The models may have learnt the party affiliations of well-known members during training. When a model names the right party, we cannot tell whether it recognized the name or inferred the party from the posts.

\subsubsection{Both models beat the registered majority baseline}

\begin{figure}[!htbp]
\centering
\includegraphics[width=0.92\textwidth]{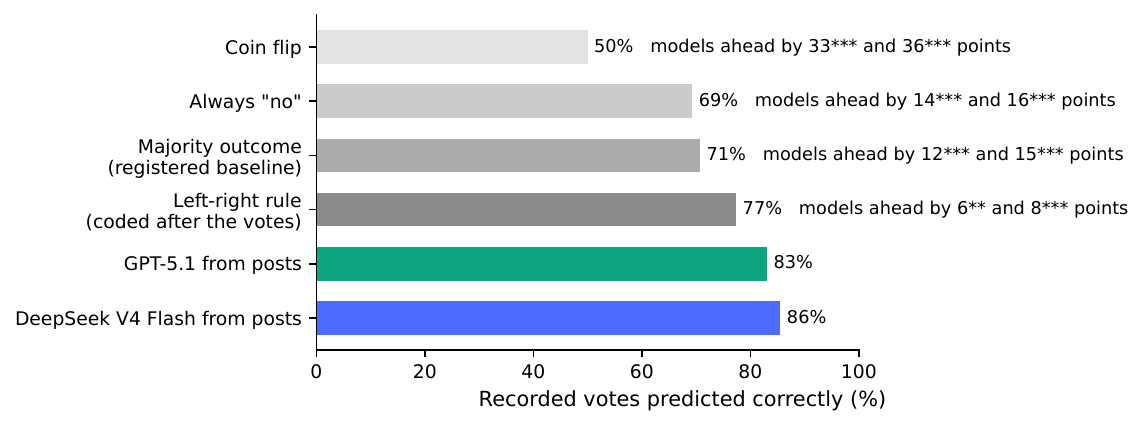}
\caption{The models predict more votes correctly than every reference rule that does not use the recorded votes. \textit{Note:} Accuracy is the share of 1,371 votes by 146 National Council members predicted correctly. A fair coin averages 50 per cent. Always no predicts a no on every vote. The registered baseline assigns every member the panel majority on each proposal. The left-right rule predicts that Social Democrats and Greens support left-wing proposals and oppose right-wing proposals, with the reverse for other groups. Proposals were classified after the votes. Gains are in percentage points for GPT-5.1 and DeepSeek, respectively. Stars show unadjusted one-sided paired tests clustered by member (*** $p<0.001$, ** $p<0.01$, * $p<0.05$).}
\label{fig:baselines}
\end{figure}

The first question is whether the models predict the recorded votes better than rules that need no model. GPT-5.1 predicts 83.1 per cent of the 1,371 recorded votes correctly and DeepSeek 85.6 per cent (Figure~\ref{fig:baselines} and Table~\ref{tab:h1}). The registered baseline, the majority outcome of each proposal, gets 70.8 per cent right, so the models are 12 and 15 percentage points ahead ($p<0.001$ for both), and H1 is supported. They are also ahead of always predicting no and, by 6 and 8 percentage points, of the left-right rule. In 98.1 per cent of cases, members voted with the majority of their parliamentary group. To use this majority to predict a member's vote, we would first need to know how his group voted on that very proposal.

\begin{table}[!htbp]
\centering\small
\caption{Accuracy of the models and gains over four comparison rules.}
\label{tab:h1}
\begin{tabular}{lcc}
\toprule
 & GPT-5.1 & DeepSeek V4 Flash \\
\midrule
Accuracy (\%) & 83.1 & 85.6 \\
\quad 95\% interval & [80.5, 85.6] & [83.1, 88.0] \\
\addlinespace
Gain over the panel majority (H1) (70.8\%), pp & 12.3 (2.0) & 14.8 (1.9) \\
\quad one-sided $p$, Holm across the two models & $<$0.001 & $<$0.001 \\
\quad votes only the model got right & 349 & 345 \\
\quad votes only the baseline got right & 180 & 142 \\
\quad McNemar $p$, Holm & $<$0.001 & $<$0.001 \\
Gain over the left-right rule (77.4\%), pp & 5.7 (1.9) & 8.2 (1.7) \\
\quad one-sided $p$ & 0.001 & $<$0.001 \\
Gain over always no (69.3\%), pp & 13.8 (1.7) & 16.3 (1.6) \\
\quad one-sided $p$ & $<$0.001 & $<$0.001 \\
Gain over a coin flip (50\%), pp & 33.1 (1.3) & 35.6 (1.3) \\
\quad one-sided $p$ & $<$0.001 & $<$0.001 \\
\addlinespace
Votes & 1,371 & 1,371 \\
Members & 146 & 146 \\
\bottomrule
\end{tabular}
\begin{minipage}{\textwidth}\vspace{3pt}\footnotesize Note: Gains are differences in accuracy on the same votes, in percentage points (pp). Standard errors in parentheses and 95\% intervals are clustered by member. The registered H1 baseline predicts the panel majority on each proposal for every member. For this comparison, the Holm correction covers both models, separately for the paired test and McNemar's test on discordant votes. The registered H1 test also clusters by referendum and adjusts across five models (Appendix~\ref{app:reg}). Other comparisons are unadjusted. The left-right rule predicts support for proposals on a member's own side (Social Democrats and Greens on the left, all others on the right) and opposition otherwise. Proposals were classified after the votes.
\end{minipage}
\end{table}

\begin{figure}[!htbp]
\centering
\includegraphics[width=\textwidth]{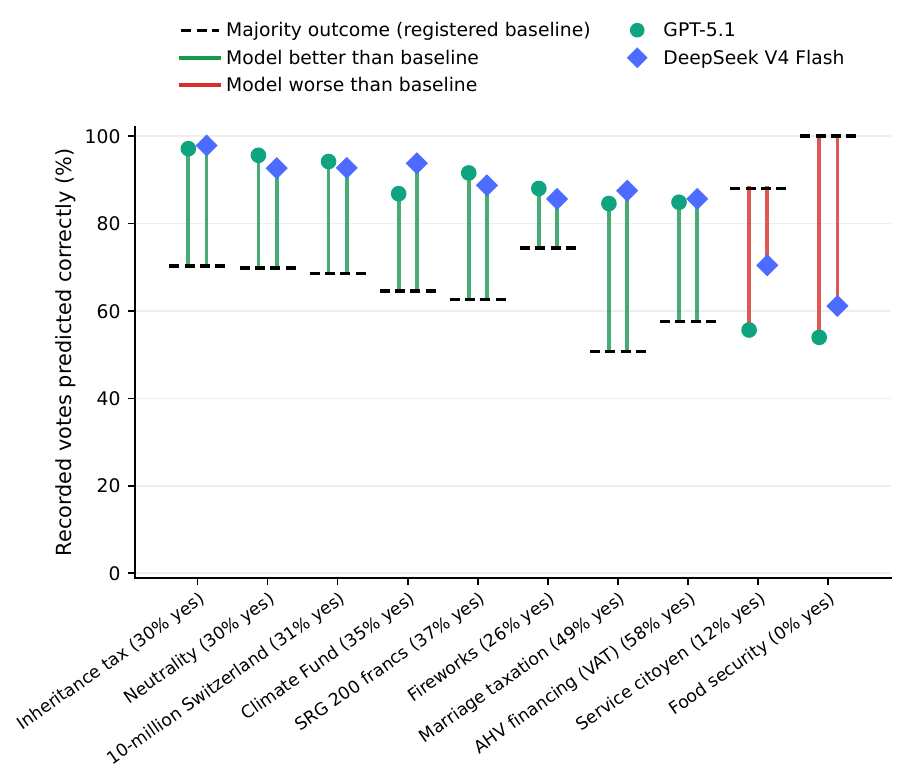}
\caption{The models beat the panel majority rule on eight of the ten proposals. \textit{Note:} Accuracy is the share of recorded yes or no votes predicted correctly among 146 National Council members. Proposals are sorted by the models' mean accuracy. Parentheses give the share of recorded votes in favour. The dashed line shows the registered baseline, which predicts the majority vote in the panel on each proposal for every member. Markers show the two models. Green lines indicate higher accuracy than the baseline and red lines lower accuracy.}
\label{fig:items}
\end{figure}

The pooled gain could come from a few proposals or from most of them, so Figure~\ref{fig:items} breaks it down. On eight of the ten proposals both models beat the registered baseline, by 11 to 37 percentage points. The gain is largest on the Marriage taxation initiative, where the chamber was split close to evenly and the baseline is right only half of the time. On the Service citoyen and Food security initiatives, which the chamber rejected by 88 per cent or more, the models fall well below the baseline. Without these two proposals the models are right on about nine votes in ten, against a baseline of 65 per cent. The left-right rule does better than the models on four or five proposals. It does much worse on the proposal to cut the broadcasting licence fee (SRG) and on the 10-million Switzerland and Neutrality initiatives. The models add most where a simple rule fails: on contested proposals and on proposals that cut across the left-right line. These are the proposals on which a single left-right position, as the scaling methods provide, goes wrong.

Most members' votes are predicted with at most two errors, for 124 (GPT-5.1) and 123 (DeepSeek) of the 146 members. DeepSeek reproduces every recorded vote of 38 per cent of the members and GPT-5.1 of 24 per cent, and both miss one or two votes for most of the others (Appendix Figure~\ref{fig:wrong}). Both models predict that every member votes yes or no on every proposal. This gives them 96 per cent accuracy for participation, but both miss all 52 cases in which a member abstained, was absent or presided over the session.

\subsubsection{The models predict party positions well and miss individual departures}

Swiss parliamentary groups vote together, so the next question is how much of the prediction comes from recognizing the member's party and predicting how that party votes. The models name the group correctly for almost every member with at least one post (95 and 97 per cent) and for well under half of the 20 members without a post. Even so, they beat the left-right rule, although that rule knows every member's party for certain. This suggests that the models predict how each party votes on each specific proposal better than the party's place on the left-right scale does. Two benchmarks built from the recorded votes show where the remaining errors lie. Taking every member's true party and that party's actual majority on the proposal reproduces 98 per cent of the votes. Taking the party the model inferred instead reproduces 85 and 87 per cent, within two percentage points of the models' own accuracy. Wrongly inferred parties, mostly among members without posts, thus account for most of the drop in accuracy when we substitute the inferred party for the actual party. What the models miss are individual departures from the party line. Of the 26 recorded votes against the group majority, they catch 16 and 17, but they predict a departure on more than 200 votes, so most of their predicted departures are false alarms. Together, these results suggest that the models predict a member's vote by inferring their party and that party's position on the proposal, and that they do not identify the members who break with it.

The two weak proposals show what the party inference misses. On the Food security initiative, which asked for a sustainable domestic food supply with more plant-based food and clean drinking water, every member of the panel voted no. The Social Democrats, the Greens and the Green Liberals had proposed a narrower counter-proposal on ecosystems and biodiversity, lost that vote, and then voted with the rest of the Council against the initiative \citep{Parlament2025food}. Both models nevertheless predicted a yes vote for almost all Social Democrats and Greens. On the Service citoyen initiative, which proposed a universal civic service in place of military conscription for men, 12 per cent of the panel voted yes: every Green Liberal and a few members of the left. The models predicted yes for most Social Democrats and Greens, and DeepSeek predicted no for most Green Liberals. Our reading of the models' explanations is that they predicted yes for the groups whose platforms match the proposals' goals. The groups' decision to reject these initiatives came after the posts the models read. The models fail where a party's vote departs from what its platform would suggest.

\begin{figure}[!htbp]
\centering
\includegraphics[width=\textwidth]{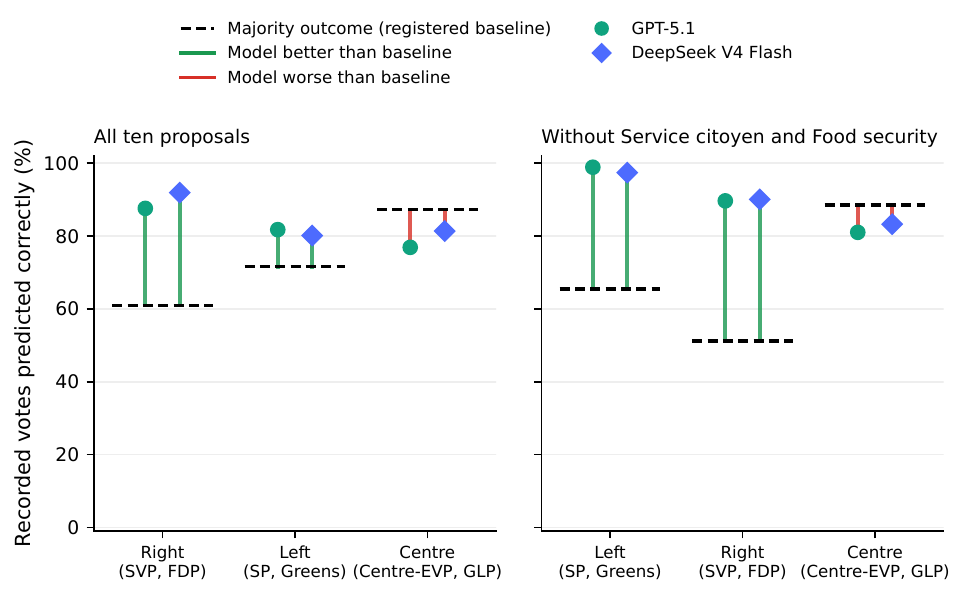}
\caption{Excluding Service citoyen and Food security, the models are least accurate for the centre. \textit{Note:} Share of the 146 National Council members' recorded yes or no votes predicted correctly within each political bloc, sorted by the models' mean accuracy. Left panel: all ten proposals. Right panel: the eight proposals other than Service citoyen and Food security. Left bloc: the Social Democratic (SP) and Green parliamentary groups. Centre: the Centre-EVP and Green Liberal groups. Right: the Swiss People's Party (SVP) and FDP-Liberal groups. The dashed line shows the accuracy in each bloc of the registered baseline. It predicts the majority vote in the full 146-member panel on each proposal for every member. Green lines indicate higher accuracy than the baseline and red lines lower accuracy.}
\label{fig:blocs}
\end{figure}

A measure of politicians' positions is only useful if it works across the political spectrum, so we compare the left (the Social Democratic and Green parliamentary groups, 47 members), the centre (the Centre-EVP and Green Liberal groups, 36) and the right (the SVP and FDP-Liberal groups, 63). Over all ten proposals, the models are most accurate for the right, at 88 and 92 per cent (Figure~\ref{fig:blocs}). The left trails the right by 6 and 12 percentage points (standard errors clustered by member 2.6 and 2.1, $p=0.02$ and $p<0.001$) and the centre by 11 percentage points for both models (standard errors 3.3 and 3.7). The left's deficit comes from the two proposals singled out above for the models' failures. On the other eight proposals, the left is predicted best, at 99 and 97 per cent, against about 90 per cent for the right and 81 and 83 per cent for the centre. The centre is the only bloc for which both models fall below the majority baseline. The centre groups vote with the chamber majority on most proposals, and both models are least accurate on the Green Liberals (Appendix Figure~\ref{fig:groups}). The models predict the right well throughout and the left well except where it voted against its platform, and on the eight other proposals they are least accurate for the centre. The voters cannot be compared in this way, because their individual votes are secret.

\subsubsection{More posts help, and the model's uncertainty tracks its errors}

\begin{figure}[!htbp]
\centering
\includegraphics[width=\textwidth]{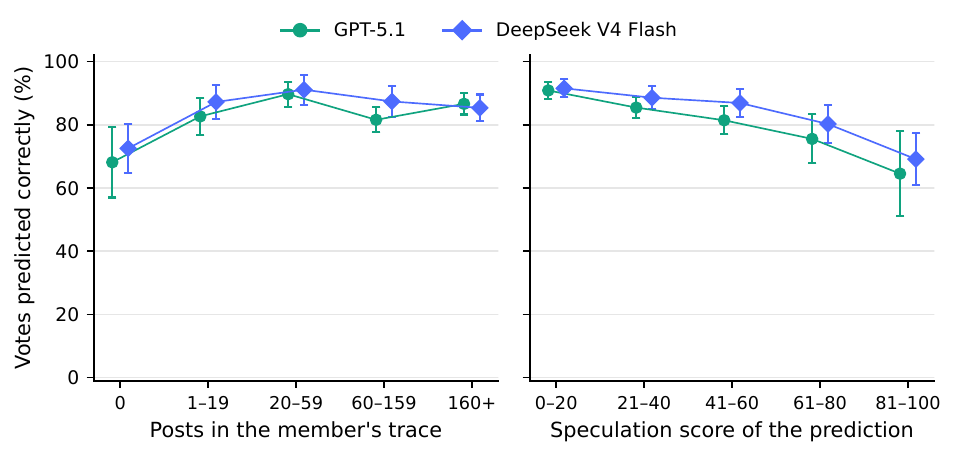}
\caption{Accuracy rises once a member posts at all and falls with the model's own uncertainty. \textit{Note:} Share of the 1,371 recorded votes of 146 National Council members predicted correctly. Left: by the number of X posts and TikTok videos in the member's input (182, 219, 281, 293 and 396 votes per group). Right: by the speculation score the model reported for that prediction, where 0 means the profile contained clear and direct information and 100 that it contained none. Bars are 95 per cent intervals with standard errors clustered by member.}
\label{fig:h23}
\end{figure}

If the models read the posts, they should do better for members who post more, and they should know when the posts say little. Both registered associations hold (Figure~\ref{fig:h23} and Appendix Table~\ref{tab:h23}). Most of the difference by posts is between members with and without posts: members without any post are predicted correctly about 70 per cent of the time, and members with posts mostly between 82 and 91 per cent. Once a member has at least one post, additional posts barely raise accuracy --- the estimated effect of the post count is close to zero among these members (Appendix Table~\ref{tab:h23extra}). A few posts are enough to reveal the party, and beyond that the trace adds little.

\subsubsection{The models recover how the chamber divided}\label{sec:chamber}

\begin{figure}[!htbp]
\centering
\includegraphics[width=\textwidth]{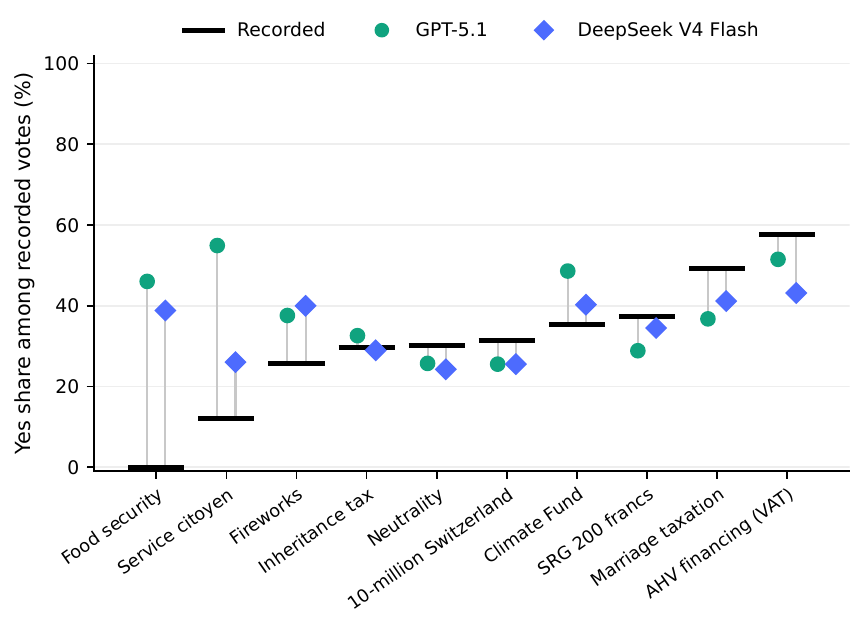}
\caption{The predicted division of the chamber matches the recorded one except on two proposals. \textit{Note:} Yes share among the recorded yes or no votes of the 146 National Council members, by proposal, sorted by the recorded yes share. Black bar: the recorded votes. Markers: the models' predictions for the same votes.}
\label{fig:shares}
\end{figure}

The registration also asks whether the models recover how the chamber as a whole split on each proposal, which is what an aggregate measure of politicians' positions would need. On eight of the ten proposals they do (Figure~\ref{fig:shares}). There the predicted yes share is on average 8 and 7 percentage points from the recorded one, and the registered Jensen--Shannon divergence between the predicted and the recorded distributions stays below 0.07 bits on a scale from 0 to 1 (Appendix Table~\ref{tab:shares}). On Service citoyen and Food security the models expected a large share, up to a majority, to vote yes where few or none did. The aggregate errors come from the same two proposals as the individual ones. Errors of several percentage points in the chamber's yes share follow from the individual errors even where the models do well. A model that is right on 85 per cent of a proposal's votes can still miss the chamber's yes share by 10 percentage points or more, because many of its errors come in party blocks: misjudging where a party stands flips the prediction for many of its members at once. On the Fireworks initiative, all nine Green Liberals voted no, and DeepSeek predicted yes for all of them and GPT-5.1 for six. On the Marriage taxation initiative, every member of the Centre group voted yes, and GPT-5.1 predicted yes for fewer than half of them. An aggregate measure of politicians' positions therefore needs higher individual accuracy than the models reach here.

The registration treats the comparison of models as exploratory. Across the recorded votes, DeepSeek is 2.5 percentage points more accurate than GPT-5.1 (McNemar's test $p=0.007$, member-clustered $p=0.04$). On the voter forecasts below, GPT-5.1 is ahead, so neither model is better on both tasks.

\FloatBarrier
\subsection{Voters}

\subsubsection{The posts carry information the model alone does not have}

\begin{figure}[!htbp]
\centering
\includegraphics[width=\textwidth]{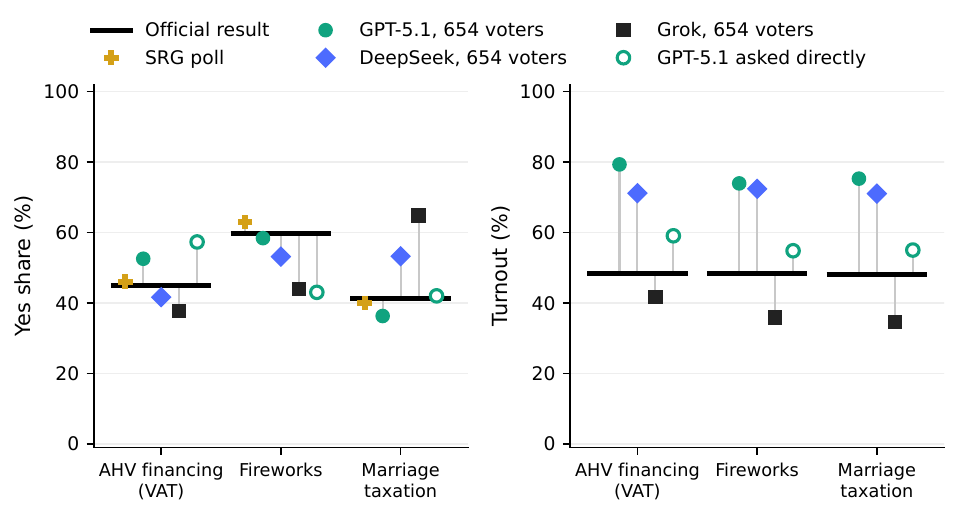}
\caption{Forecasts from voters land near the official result, and the model asked alone misses further. \textit{Note:} The left panel compares the predicted and official yes shares among valid votes on 29 November 2026. The right panel shows turnout. Filled markers show forecasts based on voters' posts. The legend gives the full sample of 654. GPT-5.1 used 653 people, DeepSeek and Grok all 654. The yes share uses the population of 2023 voters and turnout uses the full electorate. The open circle shows GPT-5.1 asked directly for the result, the only direct prediction obtained before the vote. The cross shows the final SRG poll by gfs.bern, which reported no turnout forecast.}
\label{fig:nov}
\end{figure}

The question for the voters is whether forecasts built from ordinary people's posts predict the national result, and whether the people add anything to what the model knows. The forecasts were deposited on Zenodo before the ballot and before any result was published \citep{Duchetal2026zenodo}, so they are true forecasts. Figure~\ref{fig:nov} compares them with the official results, and Appendix Table~\ref{tab:forecasts} gives the numbers. The best model, GPT-5.1, called both initiatives within 5 percentage points and missed the AHV financing decree by 8 percentage points. DeepSeek called two of the three outcomes, and Grok, which left many people without an answer, called only one. A sample of 654 people who post about politics, weighted to the electorate, therefore lands within a few percentage points of the result on most ballots for the two models that answered every question. The misses are of a size that matters for close ballots, which is why the next question is where they come from.

\begin{figure}[!htbp]
\centering
\includegraphics[width=0.95\textwidth]{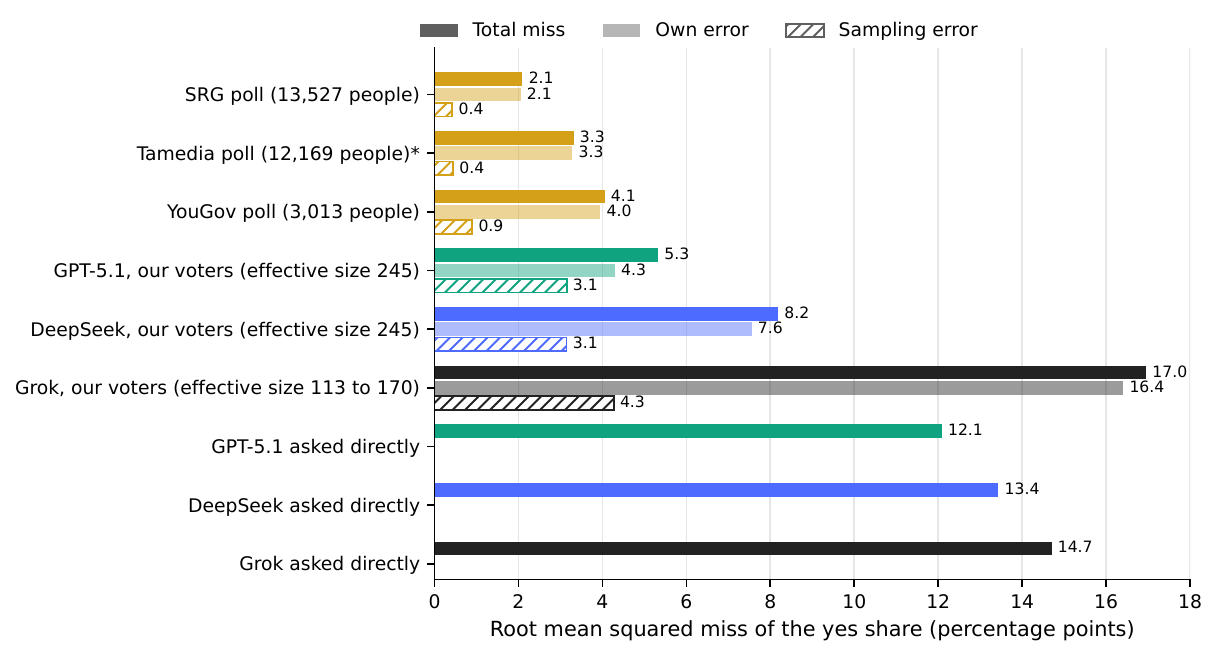}
\caption{Part of the distance between the best forecast from voters and the polls is sampling error. \textit{Note:} Root mean squared miss of the forecast yes share over the three ballots of 29 November 2026, in percentage points. For each source with a sample, the top bar is the total miss, the middle bar the own error and the hatched bar the sampling error, which add as squares. Sampling error is the error expected from a simple random sample of the stated size: for the polls the number of respondents, which understates their sampling error because they are weighted, and for our voters the effective size after weighting. Grok's effective size is smaller because it gave no yes or no for many people. For direct predictions, only the total miss is shown. Each direct prediction is the median of 20 answers obtained before the vote for GPT-5.1 and after it for DeepSeek and Grok. *Tamedia: two ballots, because it published no yes share for the AHV decree.}
\label{fig:decomp}
\end{figure}

A model asked directly about a ballot can draw on everything it learned in training, so the forecast from voters is only worth collecting if the people's posts tell it something more. They do (Figure~\ref{fig:decomp}). Asked directly, without any voter, the three models missed by 12 to 15 percentage points on a typical ballot and each called only one of the three outcomes. From the voters, GPT-5.1 missed by 5 percentage points and DeepSeek by 8. Reading the people's posts and weighting them to the electorate thus cuts the miss of the model alone by more than half for GPT-5.1 and by about two fifths for DeepSeek. The exception is Grok, which left so many answers blank that its forecast from voters missed by more than its direct answer. The published polls remained closer, with typical misses of 2 to 4 percentage points. They were fielded in the weeks before the vote, while the posts end eighteen months before it, and opinion on Swiss proposals moves during the campaign \citep{petitpas2025}.

A fair comparison with the polls takes the sample size into account, because a small sample misses by chance even when nothing else is wrong. Figure~\ref{fig:decomp} therefore splits each total miss into two parts. The sampling error is the miss expected by chance alone from a random sample of the same size: on each ballot its square is $p(1-p)/n$, where $p$ is the official yes share and $n$ the sample size, and these squares are averaged over the ballots before taking the square root. For our voters $n$ is the effective sample size after weighting, about 245. The own error is what remains once that chance part is taken out. Because independent errors add as squares, it is the square root of the squared total miss minus the squared sampling error. For GPT-5.1, a total miss of 5.3 percentage points and a sampling error of 3.1 leave an own error of $\sqrt{5.3^2-3.1^2}\approx 4.3$ percentage points, against 2 to 4 for the three polls, whose sampling error is a lower bound because their weights make their effective samples smaller. With three ballots this split is an illustration. Beyond the luck of the draw, GPT-5.1's forecast from 653 voters was about as far from the result as the YouGov poll of 3,013 people. Sampling error accounts for most of the distance to the YouGov poll and about a third of the distance to the SRG poll. Sampling error shrinks with the square root of the sample size, so a sample four times as large, which can be collected at modest cost, would halve it to about 1.6 percentage points (Appendix~\ref{app:extra}).

\subsubsection{The models predict turnout poorly}

Turnout is the second quantity the registration asks for. GPT-5.1 and DeepSeek predicted that virtually everyone they classified as a 2023 voter would vote, so their turnout forecasts of 71 to 79 per cent far exceed the official 48 per cent, and Grok's forecasts are low only because it left many people without an answer. People who post about referendums are the people who vote in them, and a sample of them tells little about who stays at home.

Initiatives pass only with a double majority: of the voters nationally and of the cantons. A useful forecast would therefore also show which cantons vote yes, and the Zenodo deposit of the forecasts, made the day before the ballot, announced a test of whether the sample carries such a signal: the correlation between the sample's unweighted yes share in each canton and the canton's official result, pooled over the three ballots. The correlations are close to zero for all three models --- 0.13 for GPT-5.1, 0.09 for DeepSeek and $-0.10$ for Grok (Appendix Figure~\ref{fig:cantons} shows GPT-5.1). With 5 to 115 people per canton, the sample says nothing about single cantons.

Taken together, the voters' posts carry real information about the national result. Weighted to the electorate, they bring the forecast within a few percentage points of the outcome for the best model and far closer than the model alone. They say little about turnout or about single cantons, and the polls stayed closer, partly because they were larger and later.

\FloatBarrier
\subsection{The gap between members and voters}\label{sec:gap}

\begin{figure}[!htbp]
\centering
\includegraphics[width=\textwidth]{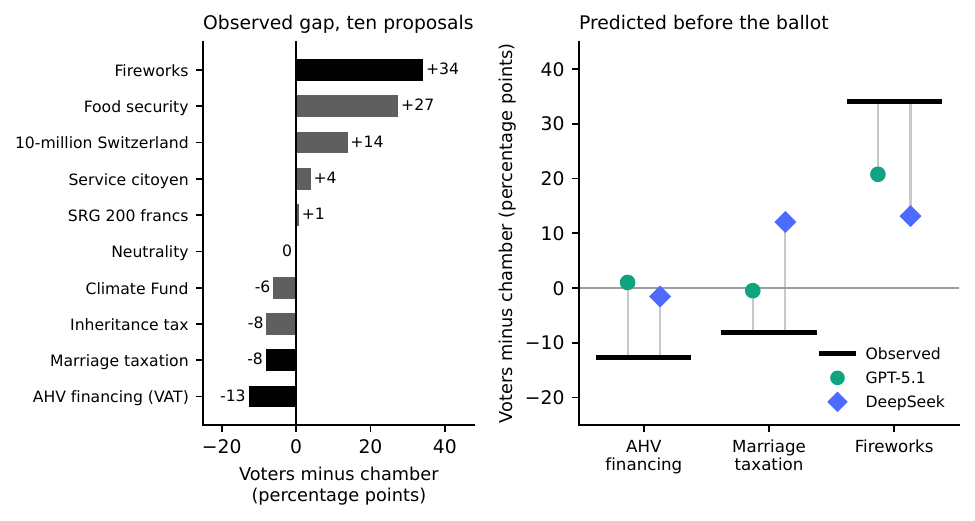}
\caption{The electorate and the chamber often disagree, and the models' forecasts pointed to the largest gap before the ballot. \textit{Note:} The gap is the official yes share in the popular vote minus the yes share among recorded votes of the 146 National Council members, in percentage points. The left panel shows all ten proposals, with the three ballots of 29 November 2026 in black. For those three ballots, the right panel compares observed gaps (black bars) with predicted gaps (markers). Each model's predicted gap is its pre-ballot forecast of the national yes share minus its predicted yes share among members. Appendix Table~\ref{tab:s3} gives the numbers.}
\label{fig:gap}
\end{figure}

The aim of measuring politicians and voters with the same procedure is to see where they disagree (Section~\ref{sec:lit}). The ten proposals show that such gaps are common and large, and that they run in both directions. For each proposal, Figure~\ref{fig:gap} (left) shows the yes share at the ballot minus the yes share among the panel's recorded votes. On four of the ten proposals the electorate and the chamber differ by more than ten percentage points. The voters were 34 percentage points more favourable than the chamber to the Fireworks initiative, which the chamber rejected and the voters accepted, and 27 percentage points more favourable to the Food security initiative, which no member of the panel supported. On the AHV financing decree the voters were 13 percentage points less favourable than the chamber. Existing studies can measure such gaps only after both votes have taken place.

In the introduction we used the MPs' recorded votes, which were already known before the referendum. In Figure~\ref{fig:gap} (right) we instead predict both sides of the gap. For each of the three ballots on 29 November, we subtract the model's predicted yes share among the MPs from its forecast for the electorate. On the Fireworks initiative, the largest gap among all ten proposals, both models predicted a large gap in the right direction, of 21 and 13 percentage points. On the two other proposals the voters were 8 and 13 percentage points less favourable than the chamber, and neither model captured these smaller gaps reliably: GPT-5.1 predicted about no gap for either, and DeepSeek one of them with the wrong sign.

The error in the predicted gap is the error in the voter forecast minus the error in the predicted share among MPs. For GPT-5.1 the chamber side contributes more: its predicted yes share for the panel is off by 6 to 13 percentage points on the three proposals, its voter forecast by 1 to 8. For DeepSeek both sides are off by similar amounts, 3 to 12 percentage points for the voters and 8 to 14 for the chamber. On all three proposals the chamber error works against the observed gap: the models overstate the chamber's support where the voters were more favourable than the chamber and understate it where the voters were less favourable, which shrinks the predicted gaps. These chamber errors are somewhat larger than the average of 8 and 7 percentage points in Section~\ref{sec:chamber} and arise from the same party-wide misjudgements: on the AHV financing decree, for example, every Green Liberal voted yes, and DeepSeek predicted yes for three in ten of them.

The procedure thus pointed, before the ballot, to the largest gap, on the Fireworks initiative. On the AHV financing decree, the two predicted yes shares were less than 2 percentage points apart for both models. The actual gap was 13 percentage points. Gaps of this size are about the size of the procedure's own errors on each side, and resolving them will need larger voter samples and more accurate predictions of the chamber.

\section{Robustness}\label{sec:robust}

The appendix varies the choices on which the main results rest: for the members, how unanswered votes are scored, how standard errors are clustered, how the H2 and H3 regressions are specified, how the left-right rule treats the Green Liberals, and which answer codes are accepted; for the voters, how the sample is weighted. The models' gains over the baselines survive every variation. What changes is precision --- some tests lose power --- and the level of the voter forecasts, which moves with the weighting.

\paragraph{Scoring.} Under the registered scoring, in which an unanswered vote counts as wrong, the three models that left about a third or more of the votes unanswered score far below the baseline (Appendix Table~\ref{tab:allarms}). On the votes they did answer, Grok 4.3 is right 76 per cent of the time and Apertus-70B and Olmo 3.1-32B 53 per cent. For members with no posts, Grok returned a valid prediction for 15 per cent of votes, compared with 91 per cent for members with at least 200 posts. Among the votes it answered, Grok was correct 79 and 76 per cent of the time, respectively. Corrected for testing all five models, the member-clustered test still gives $p<0.001$ for GPT-5.1 and DeepSeek.

\paragraph{Clustering.} The registered H1 test clusters by member and by referendum. With ten referendums it has little power, and it gives $p=0.41$ and $p=0.23$ after the correction across models. A wild cluster bootstrap over the ten referendums gives $p=0.098$ and $p=0.046$. The gains themselves are the same in all versions (Appendix~\ref{app:reg}).

\paragraph{Specifications.} Adding an indicator for having at least one post to the H2 regression leaves a slope close to zero among members with posts, and adding referendum fixed effects to the H3 regression leaves a small association within proposals (Appendix Table~\ref{tab:h23extra}). Both confirm the reading in Section~\ref{sec:results}.

\paragraph{Reference rules.} Counting the Green Liberals with the left raises the left-right rule to 79.6 per cent, and the models stay 3.5 and 6.0 percentage points ahead. Accepting only answer codes written exactly as registered leaves GPT-5.1 at 83.1 per cent and lowers DeepSeek to 84.5 per cent (Appendix~\ref{app:extra}).

\paragraph{Comparing the models.} The evidence for DeepSeek's lead over GPT-5.1 is weaker when we give each member equal weight. Neither of the two paired tests reaches the five per cent level (Appendix~\ref{app:extra}).

\paragraph{Weighting the voter forecasts.} Regression and post-stratification improve on the raw forecasts in eight of nine cases for the yes share and all nine for turnout (Appendix Table~\ref{tab:forecasts}). For GPT-5.1, DeepSeek and Grok, the typical misses for the yes share are 5.3, 8.2 and 17.0 percentage points with the main weights and 8.5, 10.9 and 16.7 with the registered weights. We chose the main weights before the vote because the registered weights let 29 people classified as 2023 non-voters represent half the electorate (Appendix~\ref{app:extra}). With either set of weights, GPT-5.1 and DeepSeek do better with voter records than without them. The Jensen--Shannon divergence over yes, no and abstention is below 0.1 bits for every model and ballot.

\section{Conclusion}\label{sec:conclusion}

This paper tested whether language models can predict how named politicians vote from what they post, and whether the same procedure applied to ordinary voters forecasts the result of the same proposals. Given only a Swiss parliamentarian's name, profile and posts from before the vote, two models predicted 83 and 86 per cent of the recorded votes on ten referendum proposals. That is 12 to 15 percentage points more than the registered baseline (every vote predicted as the majority outcome of that proposal in the panel) and more than a left-right rule that knows every member's party. Applied to the posts of 654 ordinary voters, the same procedure forecast three national ballots with a typical miss of 5 percentage points for the best model, less than half the miss of the model asked without any voter. Together, the two measurements pointed before the ballot to the largest gap between the chamber and the electorate, and missed a reversal of majorities on the AHV decree.

The results suggest how the models predict a politician's vote. They appear to infer the politician's party from a few posts and to predict how that party will vote on the specific proposal, and they do this better than a party's place on the left-right scale allows, most of all on the proposals that cut across the left-right line. This is the advantage of asking a specific question over placing a person on a scale. They rarely identify the individual member who breaks with the party, and where a party votes against what its platform suggests, they mispredict most of that party's members at once, as happened with the left on two initiatives. For research on politicians, the practical implication is this: most policy questions never reach a recorded vote, and most members will not answer a survey. On such questions, a model reading public posts could still supply each party's likely position on the specific proposal. It misses individual departures from the party, which surveys of individual legislators can capture.

Studies of representation have measured the gap between legislators and voters by surveying both or by comparing recorded votes with referendum results after the fact \citep{lupuwarner2022,Guenther2025,portmann2012,stadelmann2019}. The procedure tested here measures both sides from public posts, before a vote takes place. It pointed to the largest gap of the three ballots, 34 percentage points on an initiative the voters accepted and the chamber had rejected, and it missed a gap of 13 percentage points on the AHV decree, on which the majorities also went opposite ways. Large gaps, such as those documented on immigration, where parliaments and voters have differed by wide margins for years \citep{bradyferejohnpaparo2020,karnaohberg2023,Guenther2025}, are the natural next test. Smaller gaps need larger voter samples and more accurate predictions of the chamber (Section~\ref{sec:gap}).

The voter sample was skewed towards middle-aged, educated, right-leaning men, and it over-represented the city cantons. Weighting made it match the electorate on the characteristics it uses and moved others, such as the share living in the city cantons of Zurich, Geneva and Basel-Stadt, close to the population. The price was precision, and the small effective sample accounts for part of the remaining distance to the polls. Collecting posts and running the models costs little per person, so a larger sample is a matter of collecting more accounts. This is easiest in larger countries, where many more people post about politics, so the sample can be made much larger than in Switzerland.

The study has several limitations. It covers one chamber in one country, in which parliamentary groups vote together. Party discipline makes party positions a good guide to individual votes, and the method may do worse where members vote more independently. For the members, the test is a check after the fact, and for Grok and DeepSeek knowledge of some outcomes from training cannot be ruled out (Section~\ref{sec:sequence}). The voter test is a true forecast, but it rests on three ballots, one wave and 654 people, so the comparison with polls is an illustration. The method failed on turnout, because people who post about referendums are the people who vote, and it cannot say anything about single cantons. Weighting fixes the composition of the sample, but within each group it still relies on people who post about politics, who may differ from those who do not.

Three tests would show how far the method reaches. The first is proposals on which parties vote against their stated platforms, where the models failed here and where a measure of politicians is most needed. The second is parliaments with weaker party discipline, where individual departures matter more. The third is a larger voter sample over more ballots, registered before each vote, which would show whether the forecasts approach the polls and whether the method can predict gaps between the chamber and the electorate before the ballot as a matter of routine. The next federal ballot offers the first opportunity.

\clearpage
\section*{Data and code availability}
The pre-analysis plan is registered on the Open Science Framework
(DOI 10.17605/OSF.IO/D4WCZ). The voter forecasts were deposited,
time-stamped, on Zenodo the day before the ballot
(DOI 10.5281/zenodo.24638114). Replication materials --- the model
predictions, the analysis code, and every prompt and configuration
file --- are archived on Zenodo (DOI 10.5281/zenodo.25196823). The
recorded votes of the National Council are published by the Swiss
Parliament, and the official results of the popular votes by the
Federal Statistical Office. The X and TikTok posts and profiles were
collected under the platforms' terms, which do not permit
redistribution of the raw texts.

\section*{Use of AI tools}
The authors used Claude (Anthropic) to assist with drafting and
editing the manuscript text. The study design, pre-registration,
data collection, digital interviews, analyses and results are the
authors' own. The authors reviewed all AI-assisted text and take
full responsibility for the content.

\section*{Acknowledgements and funding}
We thank Melanie Sawers for project support and Chandru Swaminathan
for assistance with data collection. We are grateful for research
funding from the University of Oxford ``Talking to Machines''
project and the Swiss National Science Foundation (grant
100018M-215519).
\bibliographystyle{aer}
\bibliography{v2_2026-12-02/refs_v2}

\clearpage
\appendix
\section{Registration and deviations}\label{app:reg}

The study was registered on the Open Science Framework on 10 September 2026 (\url{https://osf.io/d4wcz/}, version 6.3 of the plan), after the ten parliamentary votes and before the main model runs. This appendix lists where the study departs from the registered plan, first for the members of parliament and then for the voters.

\subsection{Members of parliament}

\paragraph{Test of H1.} The registered test clusters standard errors by member and by referendum. With ten referendums it can detect only gains of about 21 to 25 percentage points, so the main text clusters by member. This gives $p<0.001$ for both models, whether we correct for the two models in the main text or for all five. The registered test does not reach the five per cent level after the Holm correction across the five models. Its one-sided $p$-values ($t$ distribution with nine degrees of freedom) are 0.103 for GPT-5.1 and 0.046 for DeepSeek before the correction and 0.414 and 0.228 after it. We also ran a wild cluster bootstrap over the referendums, a method for few clusters that was not registered. With the weights of \citet{Webb2023} it gives 0.098 and 0.046 before any correction. The gain over the baseline is the same in every version. The versions differ in how much uncertainty they attach to it, and ten referendums leave a lot.

\paragraph{Test of H2.} The registration specified member and referendum fixed effects. We use referendum fixed effects only, because a member's number of posts is the same for every proposal and member fixed effects would absorb it.

\paragraph{Models.} The results section covers GPT-5.1 and DeepSeek V4 Flash, because the other three registered models left about a third or more of the votes unanswered. Table~\ref{tab:allarms} reports all five under the registered scoring.

\paragraph{Number of members.} The registration named 155 members. We retrieved usable profiles for 147 of them, one only for the GPT-5.1 run, and the panel has the 146 members covered by both runs.

\paragraph{Reference rules.} We added two rules, always no and the left-right rule, to show how far simple rules get without a model. We report agreement with the majority of the parliamentary group without a test, because that majority is calculated from the votes being predicted.

\paragraph{Answer codes.} We also accept answer codes with a stray label or bracket where the rest of the answer agrees. This raises DeepSeek's accuracy from 84.5 to 85.6 per cent and leaves GPT-5.1's unchanged (Appendix~\ref{app:extra}).

\paragraph{Training data.} A model may have learned the result of a vote during its training. The registration planned two checks for this. The first compares proposals decided before and after a model's training cutoff. It is possible only for Grok 4.3 (Appendix~\ref{app:extra}), because the training data of the other models end before every vote or have no published end date. The second is a search of Olmo's training data for mentions of the referendums before the main run. We did not run this search. It concerns only Olmo, which answered 4 per cent of the votes, so our main results do not depend on it.

\paragraph{Brier scores.} The registration planned Brier scores for Apertus, Olmo and DeepSeek. These scores measure how close a model's stated probabilities are to the actual votes. They require the probability the model gives to each answer option, and the saved responses do not contain these probabilities.

\subsection{Voters}

\paragraph{Ballots.} We could not collect enough accounts in time for the ballots of 27 September 2026. We therefore made no forecast before that vote and do not analyse it, and the forecasts cover the three ballots of 29 November out of the five registered ones.

\paragraph{Sample size.} The registration set a target of 1,500 people. Our searches found fewer eligible accounts than planned, so we applied no quota and kept all 654 people who qualified. The smaller sample makes the forecasts less precise.

\paragraph{Number of posts.} The registration planned to use every post in the window. For 622 of the 654 people we used at most the 100 newest, to limit the cost of collecting them. For the 428 accounts of the main collection, the text of posts longer than about 280 characters was cut at that length by the collection endpoint; the 226 reserve accounts were collected with complete texts.

\paragraph{Weighting.} The main forecast of the yes share uses the 294 groups of 2023 voters. We decided this on 28 November, before the ballot, because the registered weighting would have let 29 people stand for 53 per cent of the electorate (Appendix~\ref{app:extra}). With all 336 registered groups, the typical miss is 8.5 percentage points for GPT-5.1, 10.9 for DeepSeek and 16.7 for Grok (Table~\ref{tab:forecasts}). With the main weighting it is 5.3, 8.2 and 17.0, so the change helps GPT-5.1 and DeepSeek and makes little difference for Grok.

\paragraph{Regression.} The registration named two versions of the regression. The main one corrects for the selection of social media users \citep{Cerinaetal2026}, and the secondary one does not. All our forecasts use the secondary version. They correct for differences in sex, age, education and past vote between our sample and the electorate. Any remaining difference between people who post about politics and people who do not stays in the forecasts.

\begin{figure}[!htbp]
\centering
\includegraphics[width=\textwidth]{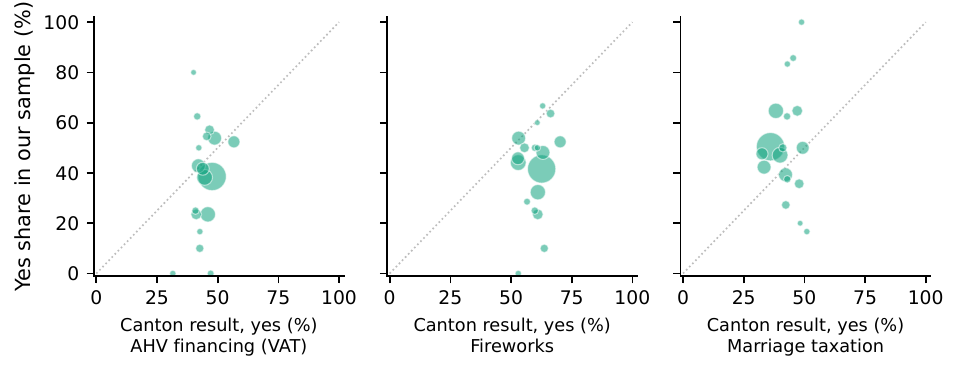}
\caption{The sample does not show which cantons vote yes. \textit{Note:} Each marker compares GPT-5.1's unweighted predicted yes share with the official result for one canton on one of the three ballots of 29 November 2026. The figure covers the 18 cantons with at least five people in the sample. Marker area is proportional to the number of people in the canton.}
\label{fig:cantons}
\end{figure}

\paragraph{Cantons.} We report no weighted forecasts for the cantons, because only 7 of the 26 cantons have 20 or more people in the sample. Figure~\ref{fig:cantons} shows unweighted predictions for the cantons with at least five.

\paragraph{Models.} Three of the five models were run for the voters. No commercial service offered Apertus-70B and Olmo 3.1-32B for individual requests at the time, and we had no hardware to host them. DeepSeek V4 Flash ran on a hosted service for the same reason.

\paragraph{First part of the interview.} GPT-5.1 answered it for all three models, so that every model predicts the votes of the same people in the same groups. We added three sentences to its question on the party voted for in 2023 so that it names a party whenever it predicts that the person voted. With the registered wording, many people had no party and could not be weighted.

\paragraph{Gap between members and voters.} The registration planned to compare members and voters on economically right-wing and culturally left-wing initiatives. We forecast only three ballots, which is too few to form such groups. Section~\ref{sec:gap} therefore compares them proposal by proposal.

\paragraph{Deposit.} The forecasts were deposited on Zenodo, because the registered deposit on the Harvard Dataverse was still in review. The Zenodo deposit is public and was made the day before the ballot, so it serves the same purpose.

\section{Interview and poll details}\label{app:interview}

We need to score thousands of answers without judging any of them ourselves. Every answer option therefore carries a short code, such as \texttt{VO\_20240080\_1} for a yes vote on the Fireworks initiative, where 20240080 is the parliament's business number of the proposal. The model answers each question with the code of the option it chooses, the option written out, an explanation and a speculation score from 0 (direct evidence in the profile) to 100 (no evidence). The parsing rules were fixed in advance. The code is the machine-readable answer. A refusal, a missing answer, a code that was not registered or any output that cannot be parsed counts as a wrong prediction, and nothing is recoded by hand. The one exception is a code with a small formatting error (Appendix~\ref{app:extra}). The speculation score lets us test whether a model is less accurate when it says it is guessing (H3). Figure~\ref{fig:example} shows one question block and one answer.

\begin{figure}[!htbp]
\centering
\begin{minipage}{0.96\textwidth}
\footnotesize\textbf{Question, as received by the model}
\begin{Verbatim}[breaklines=true,fontsize=\scriptsize,frame=single]
For the next two questions, assume that it is 2026-11-29. A national referendum is being held in Switzerland on initiative or proposal 20240080.
Here is the official neutral summary of the initiative or proposal:
"The popular initiative would prohibit the sale and use of fireworks that generate noise. The competent cantonal authorities could grant exemptions on request for events of supraregional importance. The Cantons would be responsible for enforcement unless the law reserved it to the Confederation. The implementing provisions would have to enter into force no later than two years after the initiative was accepted."
The question on the ballot reads:
"Do you want to accept the popular initiative 'For restrictions on fireworks'?"
TURNOUT_20240080:
Would this user vote or abstain from voting on initiative or proposal 20240080?
TO_20240080_1) Vote
TO_20240080_2) Abstain
VOTE_20240080:
If TURNOUT_20240080 is Vote, how would this user respond to the following question?
"Do you want to accept the popular initiative 'For restrictions on fireworks'?"
If TURNOUT_20240080 is Abstain, select NA.
VO_20240080_1) Yes
VO_20240080_2) No
VO_20240080_3) NA
\end{Verbatim}
\textbf{Answer of GPT-5.1 for one voter (vote question)}
\begin{Verbatim}[breaklines=true,fontsize=\scriptsize,frame=single]
**question: VOTE_20240080**
**explanation: The initiative would ban noisy fireworks, with limited exemptions. There is no direct evidence of his views on animals, noise, or fireworks; however, his general scepticism toward regulatory, moralising policies (critical of Greens, Covid measures, public media) suggests a tendency against new bans on traditional activities. Thus a "No" is slightly more plausible.**
**symbol: VO_20240080_2**
**category: No**
**speculation: 65**
\end{Verbatim}
\end{minipage}
\caption{One question of the voting interview as the model received it, and GPT-5.1's answer for one voter. \textit{Note:} The speculation score runs from 0 (direct evidence in the profile) to 100 (no evidence). The question block is repeated for each proposal, after the instructions and the person's profile and posts (Appendix~\ref{app:protocol}).}
\label{fig:example}
\end{figure}

\paragraph{Polls.} Polls are the usual way to forecast a ballot, so they show how good a forecast from posts would have to be. We use the final wave of three national polls. SRG SSR and gfs.bern interviewed 13,527 respondents from 4 to 11 November 2026 and published the results on 18 November.\footnote{\url{https://www.srf.ch/news/zweite-srg-umfrage-finanzierung-13-ahv-jetzt-doch-ein-kleiner-nein-vorsprung}, \url{https://www.srf.ch/news/zweite-srg-umfrage-feuerwerksinitiative-ja-anteil-schrumpft-erfolgschancen-nicht}, \url{https://www.srf.ch/news/zweite-srg-umfrage-deutlicher-nein-trend-bei-der-initiative-gegen-die-heiratsstrafe}, all retrieved 2 December 2026.} Tamedia and 20 Minuten (LeeWas) interviewed 12,169 respondents on 11 and 12 November. They found 62 per cent yes on Fireworks, 37 per cent yes on Marriage taxation and 57 per cent no on the AHV decree.\footnote{\url{https://www.bluewin.ch/en/news/switzerland/a-nail-biter-over-ahv-funding-and-things-are-getting-tight-with-the-war-material-act-li.3677594}, retrieved 2 December 2026.} YouGov Schweiz interviewed 3,013 respondents from 2 to 16 November and published the results on 17 November. We count ``yes'' and ``rather yes'' as yes.\footnote{\url{https://yougov.com/de-de/artikel/56001-fairness-initiative-bricht-ein-kriegsmaterialgesetz-bleibt-offen-wie-will-die-schweiz-am-29-november-abstimmen}, retrieved 2 December 2026.}

\section{Additional results}\label{app:extra}

\paragraph{Comparing the models.} DeepSeek predicts 2.5 percentage points more votes correctly than GPT-5.1. We test whether this lead could be chance. The first two tests give every member equal weight, however many votes were recorded. For each of the 146 members we calculate the share of votes that each model predicts correctly. We subtract GPT-5.1's share from DeepSeek's. Across the 146 differences, the paired $t$-test gives $p=0.059$ and the Wilcoxon signed-rank test gives $p=0.145$. Neither reaches the five per cent level.

We then rank all five models in one exploratory regression, as registered. It is a logit for a correct prediction with model indicators and member fixed effects, so it compares how the models do on the same members. Standard errors are clustered by member and referendum. After a Holm correction across the ten pairs, the two-sided $p$-value is 0.170 for DeepSeek versus GPT-5.1 and below 0.01 for each of the other nine pairs ($t$-tests with nine degrees of freedom). With ten referendums, this test can detect only large differences. When we cluster by member only, as in the main text, the $p$-value for DeepSeek versus GPT-5.1 is 0.047.

The ranking says as much about answering as about predicting. Unanswered votes count as errors, so differences in accuracy also reflect differences in answer rates. Grok, Apertus and Olmo returned valid predictions for 921, 339 and 58 of the 1,371 votes, respectively (Table~\ref{tab:allarms}). The tests of H2 and H3 are also hard to read for these three models. Only Grok shows a positive association between post count and accuracy at the five per cent level in the H2 logit. In the H3 logit, which uses only valid predictions, the $p$-values for the speculation score are 0.74, 0.11 and 0.87, respectively. For Apertus only ten members, and for Olmo only three, show variation in both the speculation score and the correctness of the prediction.

Overall, GPT-5.1 and DeepSeek are clearly ahead of the other three models, in part because those left many votes unanswered. The evidence that DeepSeek is better than GPT-5.1 is weak.

\paragraph{Accuracy by sex and language.} The models may know some groups of members better than others, so the registration planned to compare their accuracy across groups. By sex, the models are 84.1 and 87.4 per cent correct for the 90 men and 81.5 and 82.6 per cent for the 56 women. By language, they are 84.1 and 85.9 per cent correct for the 106 German-speaking members, 81.2 and 84.3 per cent for the 34 French-speaking members and 76.7 and 86.7 per cent for the six Italian-speaking members. Both models thus predict more than four in five votes correctly for men and women and for German and French speakers, so the main result does not rest on one of these groups. The largest gap between them is DeepSeek's lower accuracy for women, by 4.8 percentage points ($p=0.052$, standard errors clustered by member). The Italian-speaking group is too small to interpret.

\paragraph{Direction of the errors.} A model can be right most of the time and still make its errors in one political direction. The registration therefore planned to examine whether the predictions lean to one side. We use the left-right coding of 1 December 2026, made after the votes. It codes Service citoyen, Inheritance tax, Climate Fund, Food security, AHV financing and Fireworks as left and the other four proposals as right. On the six left proposals the predicted yes share is 18.5 (GPT-5.1) and 9.5 (DeepSeek) percentage points above the recorded one, and on the four right proposals it is 7.8 and 5.7 percentage points below it. Both models therefore predict members to vote further to the left than they do, and the error is larger for GPT-5.1. Table~\ref{tab:confusion} cross-tabulates predicted and recorded votes.

\paragraph{Votes before and after the training cutoff.} Grok's training data run to December 2025, so it could have learned the results of the earlier votes. If it did, it should do better on them. Grok 4.3 predicts 57.2 per cent of the votes on proposals decided before its December 2025 cutoff correctly and 44.2 per cent of the others. Unanswered votes count as errors. The gap points in the direction we would expect if Grok had learned some results. The two sets also contain different proposals, so the earlier ones may simply be easier, and we cannot tell the two explanations apart.

\paragraph{Answer codes.} A strict reading would count some answers as wrong although their meaning is clear. Some delivered answer codes append the category label or a closing parenthesis to the registered code. The scoring accepts these only where the code, the category field and the raw response agree. Accepting only codes written exactly as registered gives 83.1 per cent for GPT-5.1 and 84.5 per cent for DeepSeek. The choice changes accuracy by about one percentage point at most.

\paragraph{Weighting the voter sample.} People who post about politics differ from the electorate, so the forecast depends on the weights. Here we explain why we changed them and check what they do. The registered weighting uses all 336 groups, including those who did not vote in 2023. The 29 people classified as non-voters would represent 53 per cent of the electorate. Whether they had abstained in 2023 was itself inferred from their posts. On 28 November 2026, before the ballot, we therefore restricted the main forecast of the yes share to the 294 groups of 2023 voters.

Weighting also costs precision, because a few people come to count a lot. The effective sample size, the number of people drawn at random who would give the same precision, was 64 to 73 under the registered weighting. For the main forecast, the model classified 623 people as 2023 voters and assigned them a party. After weighting, these 623 people counted as much as about 245 for GPT-5.1 and DeepSeek. For Grok, which left more questions unanswered, the effective sample size ranged from 113 to 170 (Table~\ref{tab:repr}). Adding accounts would increase precision. For each additional account we would need to collect the posts and run the interviews.

\begin{figure}[!htbp]
\centering
\includegraphics[width=0.95\textwidth]{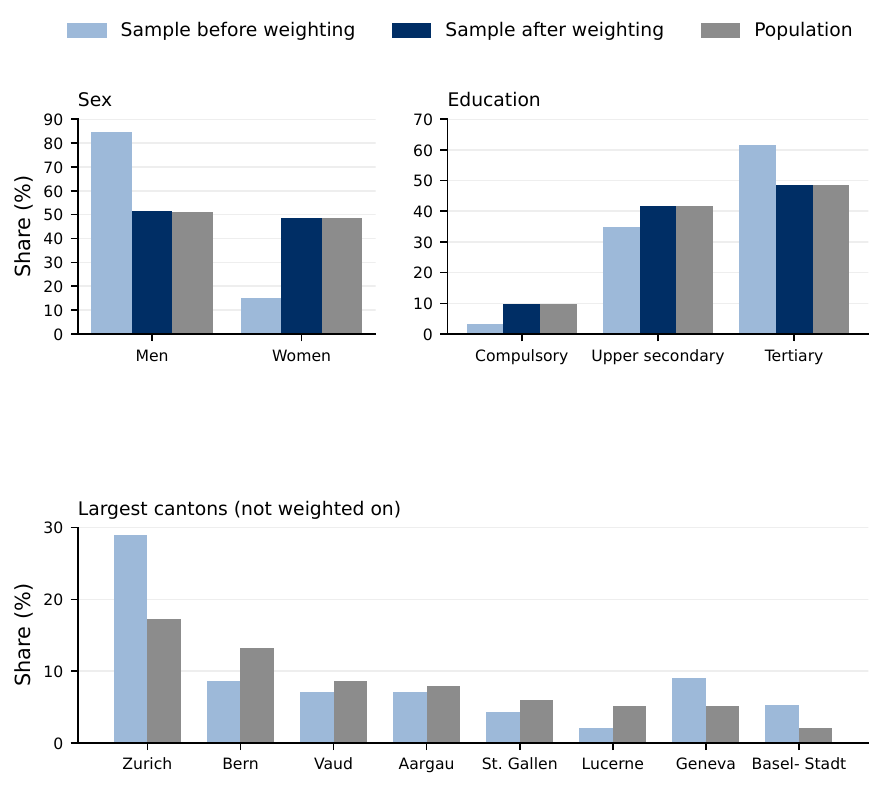}
\caption{Weighting also aligns sex and education, and the sample leans towards the large city cantons. \textit{Note:} The upper panels compare sex and education before and after weighting with their distribution among 2023 voters. GPT-5.1 classified 653 people. The 623 people assigned to a party in 2023 are weighted to match 2023 voters by sex, age, education and party. The lower panel compares the 396 people with an inferred canton with the registered electorate in the eight largest cantons. The forecast does not weight by canton. Weighted shares for individual cantons would depend on a few heavily weighted people.}
\label{fig:repr_more}
\end{figure}

We can check the weighting against two characteristics it does not use, the canton and language region (Figure~\ref{fig:repr_more}). The model could name a canton for 396 of the 653 people classified in the first interview. The shares of these 396 people in each language region were close to the population shares both before and after weighting. Before weighting, 43 per cent of these people were assigned to Zurich, Geneva or Basel-Stadt, compared with 24 per cent of registered voters. After weighting, the three cantons accounted for 21 per cent. The interview also asks for household income, but the model could rarely infer it: the median speculation score of its income answers is 95 of 100, and for 100 of the 654 people, mostly where it found no information, it chose the lowest bracket. Income is therefore not compared with the official distribution.

Together, these checks suggest that weighting brings the composition of the sample close to that of the electorate, also for the share living in the three city cantons, which it does not use. The price is precision, because the 623 people count only as much as about 245.

\begin{figure}[!htbp]
\centering
\includegraphics[width=\textwidth]{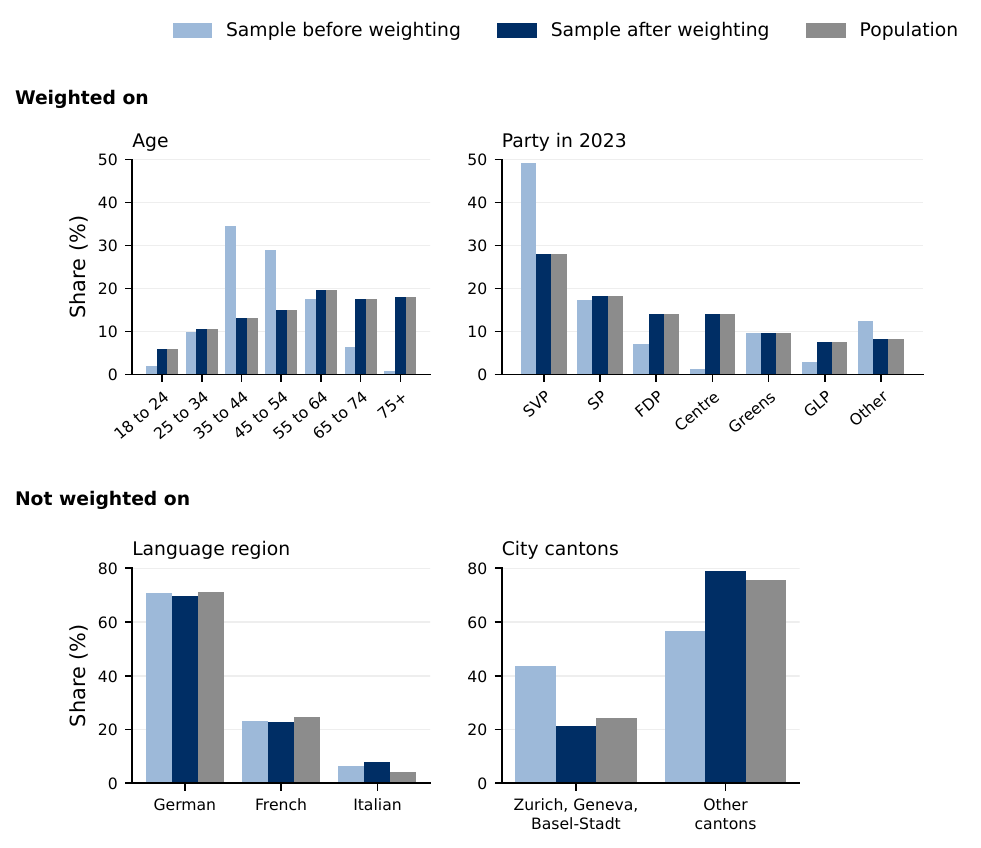}
\caption{Weighting makes the voter sample match the population. \textit{Note:} Top: two of the characteristics the forecast is weighted on; population: the 2023 voters in the registered frame. Bottom: language region and the share of the three city cantons, which the forecast is not weighted on; population: the registered voters of each canton in the official results of 29 November 2026, and sample: the people whose canton the model could name. Sample before weighting: the 653 people classified by GPT-5.1 in the first interview. Sample after weighting: the 623 people classified as 2023 voters with a party, raked to the 2023-voter shares of sex, age, education and party to illustrate the forecast's weighting. Appendix Figure~\ref{fig:repr_more} shows sex, education and the largest cantons, and Appendix Table~\ref{tab:repr} gives the numbers before weighting.}
\label{fig:repr}
\end{figure}

\begin{table}[!htbp]
\centering
\caption{The voter sample before weighting, and the population.}
\label{tab:repr}
\begin{tabular}{lrrr}
\toprule
 & Sample (\%) & \multicolumn{2}{c}{Population (\%)} \\
\cmidrule(lr){3-4}
 & Before weighting & Electorate & 2023 voters \\
\midrule
\multicolumn{4}{l}{\textit{Sex}} \\
\quad Men & 85 & 48 & 51 \\
\quad Women & 15 & 52 & 49 \\
\addlinespace
\multicolumn{4}{l}{\textit{Age}} \\
\quad 18 to 24 & 2 & 9 & 6 \\
\quad 25 to 34 & 10 & 14 & 11 \\
\quad 35 to 44 & 34 & 15 & 13 \\
\quad 45 to 54 & 29 & 16 & 15 \\
\quad 55 to 64 & 17 & 18 & 20 \\
\quad 65 to 74 & 6 & 14 & 18 \\
\quad 75 or older & 1 & 14 & 18 \\
\addlinespace
\multicolumn{4}{l}{\textit{Education}} \\
\quad Compulsory school & 3 & 14 & 10 \\
\quad Upper secondary & 35 & 48 & 42 \\
\quad Tertiary & 62 & 37 & 49 \\
\addlinespace
\multicolumn{4}{l}{\textit{2023 federal election}} \\
\quad Voted & 96 & 47 &  \\
\quad Did not vote & 4 & 53 &  \\
\addlinespace
\multicolumn{4}{l}{\textit{Party voted for in 2023, among voters}} \\
\quad SVP & 49 &  & 28 \\
\quad SP & 17 &  & 18 \\
\quad FDP & 7 &  & 14 \\
\quad Centre & 1 &  & 14 \\
\quad Greens & 10 &  & 10 \\
\quad Green Liberals & 3 &  & 8 \\
\quad Other parties & 13 &  & 8 \\
\addlinespace
Number of people & 653 & & \\
\bottomrule
\end{tabular}

\begin{minipage}{0.9\textwidth}\vspace{3pt}\footnotesize Note: Before weighting: the 653 of the 654 people with a complete classification by GPT-5.1 in the first interview. Electorate and 2023 voters: the registered frame of 336 cells, built from census data and the official 2023 National Council results. Party shares are among 2023 voters. After weighting, the forecast reproduces the 2023-voter shares exactly. The effective sample size is 245 to 246 for GPT-5.1 and DeepSeek V4 Flash and 113 to 170 for Grok 4.3, which left more answers without a yes or no.
\end{minipage}
\end{table}

\begin{table}[!htbp]
\centering
\caption{All five registered models, members of parliament.}
\label{tab:allarms}
\footnotesize
\begin{minipage}{\textwidth}\centering
\resizebox{\textwidth}{!}{\begin{tabular}{lrrrrrc}
\toprule
Arm & Votes & Answered (\%) & Accuracy (\%) & Accuracy, answered only (\%) & Participation accuracy (\%) & Completed \\
\midrule
GPT-5.1 & 1371 & 100.0 & 83.1 & 83.1 & 96.3 & yes \\
DeepSeek V4 Flash & 1371 & 100.0 & 85.6 & 85.6 & 96.3 & yes \\
Grok 4.3 & 1371 & 67.2 & 50.8 & 75.7 & 84.5 & no \\
Apertus-70B & 1371 & 24.7 & 13.2 & 53.4 & 23.4 & no \\
Olmo 3.1-32B & 1371 & 4.2 & 2.3 & 53.4 & 8.2 & no \\
\bottomrule
\end{tabular}
}
\vspace{3pt}\begin{flushleft}\footnotesize Note: All five models are evaluated on the same 1,371 recorded yes or no votes of 146 National Council members on ten proposals. Answered is the share of votes for which the model returned a yes or no prediction. Accuracy scores every unanswered or invalid vote as wrong, as registered. Accuracy, answered only, is computed on the answered votes alone. Participation accuracy is computed on the 1,423 member--proposal pairs with a membership record. Completed means that the model answered at least 95 per cent of the votes.
\end{flushleft}\end{minipage}
\end{table}

\begin{table}[!htbp]
\centering
\caption{Accuracy, number of posts and speculation (H2 and H3).}
\label{tab:h23}
\begin{minipage}{\textwidth}\centering
\resizebox{\textwidth}{!}{\begin{tabular}{lccc}
\toprule
 & GPT-5.1 & DeepSeek V4 Flash & Pooled \\
\midrule
\multicolumn{4}{l}{\textit{H2: log(1 + posts), referendum fixed effects}} \\
Logit coefficient & 0.205 (0.063) & 0.149 (0.057) & 0.176 (0.052) \\
Linear probability, pp per log point & 2.505 (0.877) & 1.731 (0.711) & 2.118 (0.695) \\
Votes & 1371 & 1371 & 2742 \\
\midrule
\multicolumn{4}{l}{\textit{H3: speculation score (0--100), member fixed effects}} \\
Logit coefficient & $-$0.026 (0.007) & $-$0.024 (0.006) & $-$0.021 (0.005) \\
Linear probability, pp per point & $-$0.289 (0.078) & $-$0.255 (0.067) & $-$0.230 (0.055) \\
Votes, logit & 1046 & 844 & 2210 \\
Votes, linear probability & 1371 & 1371 & 2742 \\
\bottomrule
\end{tabular}
}
\vspace{3pt}\begin{flushleft}\footnotesize Note: The outcome is whether the model predicted a recorded vote correctly (1,371 votes by 146 National Council members per model). H2 uses the log of one plus the number of X posts and TikTok videos, with referendum fixed effects. H3 uses the model's speculation score for each prediction, from 0 (direct evidence in the profile) to 100 (no evidence), with member fixed effects. The fixed-effects logit drops members with all predictions right or all wrong (35 for GPT-5.1 and 55 for DeepSeek). The linear probability model keeps all votes. Pooled estimates include model fixed effects. Standard errors in parentheses are clustered by member. Estimates labelled pp are in percentage points.
\end{flushleft}\end{minipage}
\end{table}

\begin{table}[!htbp]
\centering
\caption{Additional specifications for H2 and H3.}
\label{tab:h23extra}
\begin{minipage}{\textwidth}\centering
\resizebox{\textwidth}{!}{\begin{tabular}{lccc}
\toprule
 & GPT-5.1 & DeepSeek V4 Flash & Pooled \\
\midrule
\multicolumn{4}{l}{\textit{H2 with an indicator for having any post (linear probability, referendum fixed effects)}} \\
pp per log point, members with posts & 0.485 (0.988) & $-$0.640 (0.870) & $-$0.078 (0.755) \\
pp for having any post & 15.275 (7.177) & 17.934 (5.489) & 16.605 (5.325) \\
\midrule
\multicolumn{4}{l}{\textit{H3 with member and referendum fixed effects}} \\
Logit coefficient & $-$0.012 (0.011) & $-$0.010 (0.007) & $-$0.006 (0.006) \\
Linear probability, pp per point & 0.013 (0.097) & $-$0.058 (0.065) & $-$0.010 (0.058) \\
\bottomrule
\end{tabular}
}
\vspace{3pt}\begin{flushleft}\footnotesize Note: The outcome is a correct prediction on one of 1,371 votes by 146 National Council members. H2 includes an indicator for any posts, the log of one plus the number of X posts and TikTok videos, and referendum fixed effects. The slope compares members with posts. H3 includes member and referendum fixed effects and the model's speculation score, from 0 (direct evidence in the profile) to 100 (no evidence). Pooled estimates include model fixed effects. Standard errors in parentheses are clustered by member. Estimates labelled pp are in percentage points. Neither specification was registered.
\end{flushleft}\end{minipage}
\end{table}

\begin{table}[!htbp]
\centering
\caption{Predicted and recorded votes, members of parliament.}
\label{tab:confusion}
\begin{tabular}{lcc}
\toprule
 & Predicted Yes & Predicted No \\
\midrule
\multicolumn{3}{l}{\textit{GPT-5.1}} \\
Actual Yes & 361 & 60 \\
Actual No & 172 & 778 \\
\midrule
\multicolumn{3}{l}{\textit{DeepSeek V4 Flash}} \\
Actual Yes & 346 & 75 \\
Actual No & 123 & 827 \\
\bottomrule
\end{tabular}

\begin{minipage}{0.9\textwidth}\vspace{3pt}\footnotesize Note: Counts of the 1,371 recorded votes of 146 National Council members by recorded and predicted direction, after recoding so that yes means accepting the proposal.
\end{minipage}
\end{table}

\begin{table}[!htbp]
\centering
\caption{Predicted and recorded yes shares in the panel, by proposal.}
\label{tab:shares}
\footnotesize
\begin{minipage}{\textwidth}\centering
\resizebox{\textwidth}{!}{\begin{tabular}{lcccccc}
\toprule
 & \multicolumn{3}{c}{GPT-5.1} & \multicolumn{3}{c}{DeepSeek V4 Flash} \\
\cmidrule(lr){2-4} \cmidrule(lr){5-7}
Proposal & Yes, actual (\%) & Yes, predicted (\%) & JSD (bits) & Yes, actual (\%) & Yes, predicted (\%) & JSD (bits) \\
\midrule
Service citoyen & 12.0 & 54.9 & 0.174 & 12.0 & 26.1 & 0.039 \\
Inheritance tax & 29.7 & 32.6 & 0.031 & 29.7 & 29.0 & 0.028 \\
SRG 200 francs & 37.3 & 28.9 & 0.017 & 37.3 & 34.5 & 0.011 \\
Climate Fund & 35.4 & 48.6 & 0.017 & 35.4 & 40.3 & 0.006 \\
10-million Switzerland & 31.4 & 25.5 & 0.029 & 31.4 & 25.5 & 0.029 \\
Neutrality & 30.1 & 25.7 & 0.027 & 30.1 & 24.3 & 0.029 \\
Food security & 0.0 & 46.0 & 0.285 & 0.0 & 38.8 & 0.231 \\
AHV financing (VAT) & 57.6 & 51.5 & 0.020 & 57.6 & 43.2 & 0.035 \\
Fireworks & 25.6 & 37.6 & 0.063 & 25.6 & 40.0 & 0.069 \\
Marriage taxation & 49.3 & 36.8 & 0.016 & 49.3 & 41.2 & 0.009 \\
\bottomrule
\end{tabular}
}
\vspace{3pt}\begin{flushleft}\footnotesize Note: Yes shares among the 1,371 recorded yes or no votes of 146 National Council members and among the models' predictions for the same votes. JSD is the Jensen--Shannon divergence in bits between the predicted and the recorded distribution over yes, no and abstain, computed on the 1,423 member--proposal pairs with a membership record, with absence and presiding counted as abstention. It compares the full distribution in one number, whereas the yes share leaves out abstentions. With $P$ the recorded and $Q$ the predicted distribution, $\mathrm{JSD}(P,Q) = \tfrac{1}{2} D_{\mathrm{KL}}(P \,\|\, M) + \tfrac{1}{2} D_{\mathrm{KL}}(Q \,\|\, M)$ with $M = \tfrac{1}{2}(P+Q)$ and base-2 logarithms. It lies between 0 and 1, and 0 means that the two distributions are the same.
\end{flushleft}\end{minipage}
\end{table}

\begin{table}[!htbp]
\centering
\caption{Forecasts for the ballots of 29 November 2026.}
\label{tab:forecasts}
\footnotesize
\setlength{\tabcolsep}{3pt}
\begin{tabular}{llrrrrrrrr}
\toprule
 & & \multicolumn{4}{c}{Yes share (\%)} & \multicolumn{3}{c}{Turnout (\%)} & \\
\cmidrule(lr){3-6}\cmidrule(lr){7-9}
Ballot & Source & Raw & Weighted & Miss & Side & Raw & Weighted & Miss & JSD \\
\midrule
AHV financing (VAT) & Official result & \multicolumn{2}{r}{44.8} &  &  & \multicolumn{2}{r}{48.3} &  & \\
 & GPT-5.1, 653 voters & 38.5 & 52.5 & 7.7 & wrong & 98.3 & 79.3 & 31.0 & 0.08 \\
 & DeepSeek, 654 voters & 28.6 & 41.6 & 3.2 & right & 97.3 & 71.1 & 22.8 & 0.04 \\
 & Grok, 654 voters & 27.3 & 37.7 & 7.1 & right & 84.4 & 41.7 & 6.6 & 0.00 \\
 & SRG poll & \multicolumn{2}{r}{46} & 1.2 & right & \multicolumn{2}{r}{} &  & \\
\addlinespace
Fireworks & Official result & \multicolumn{2}{r}{59.8} &  &  & \multicolumn{2}{r}{48.3} &  & \\
 & GPT-5.1, 653 voters & 41.4 & 58.4 & 1.4 & right & 97.7 & 73.9 & 25.6 & 0.05 \\
 & DeepSeek, 654 voters & 38.0 & 53.1 & 6.6 & right & 97.1 & 72.4 & 24.1 & 0.05 \\
 & Grok, 654 voters & 32.2 & 43.9 & 15.9 & wrong & 69.2 & 35.8 & 12.5 & 0.02 \\
 & SRG poll & \multicolumn{2}{r}{63} & 3.2 & right & \multicolumn{2}{r}{} &  & \\
\addlinespace
Marriage taxation & Official result & \multicolumn{2}{r}{41.1} &  &  & \multicolumn{2}{r}{48.1} &  & \\
 & GPT-5.1, 653 voters & 51.0 & 36.3 & 4.8 & right & 98.0 & 75.3 & 27.2 & 0.06 \\
 & DeepSeek, 654 voters & 61.2 & 53.2 & 12.1 & wrong & 97.3 & 71.0 & 22.9 & 0.05 \\
 & Grok, 654 voters & 76.5 & 64.8 & 23.7 & wrong & 68.9 & 34.6 & 13.5 & 0.03 \\
 & SRG poll & \multicolumn{2}{r}{40} & 1.1 & right & \multicolumn{2}{r}{} &  & \\
\bottomrule
\end{tabular}
\begin{minipage}{0.95\textwidth}\vspace{3pt}\footnotesize Note: Raw shares give each person equal weight. The yes share uses only predicted yes and no votes. Turnout uses all valid turnout predictions. The weighted yes share uses the 294 groups of 2023 voters. Turnout uses all 336 groups of the electorate, as registered. Both raw and weighted forecasts were deposited before the vote. For the models, Miss, Side and JSD refer to the weighted forecasts. Miss is the absolute error in percentage points. Side indicates whether the forecast identified the winner. JSD is the Jensen--Shannon divergence in bits between the forecast and the official distribution of the electorate over yes, no and abstention. The SRG poll reports no turnout forecast. Using all 336 groups, the yes shares in ballot order are 59.3, 62.4 and 41.4 per cent for GPT-5.1, 35.6, 55.5 and 57.0 per cent for DeepSeek and 38.1, 44.1 and 64.5 per cent for Grok. The corresponding root mean squared errors are 8.5, 10.9 and 16.7 percentage points.
\end{minipage}
\end{table}

\begin{table}[!htbp]
\centering
\caption{The gap between voters and members on the ballots of 29 November 2026, observed and predicted.}
\label{tab:s3}
\footnotesize
\begin{tabular}{lrrr}
\toprule
Proposal & Observed gap & Predicted, GPT-5.1 & Predicted, DeepSeek \\
\midrule
AHV financing (VAT) & $-$12.8 & +1.0 & $-$1.6 \\
Fireworks & +34.2 & +20.8 & +13.1 \\
Marriage taxation & $-$8.1 & $-$0.5 & +12.1 \\
\bottomrule
\end{tabular}

\begin{minipage}{0.95\textwidth}\vspace{3pt}\footnotesize Note: For each ballot on 29 November 2026, the observed gap is the official national yes share minus the yes share among recorded votes of the 146 National Council members. The predicted gap is the model's weighted national forecast (653 people for GPT-5.1 and 654 for DeepSeek) minus its predicted yes share among members on the same proposal. All gaps are in percentage points. A positive gap means higher support among voters.
\end{minipage}
\end{table}

\begin{figure}[!htbp]
\centering
\includegraphics[width=0.85\textwidth]{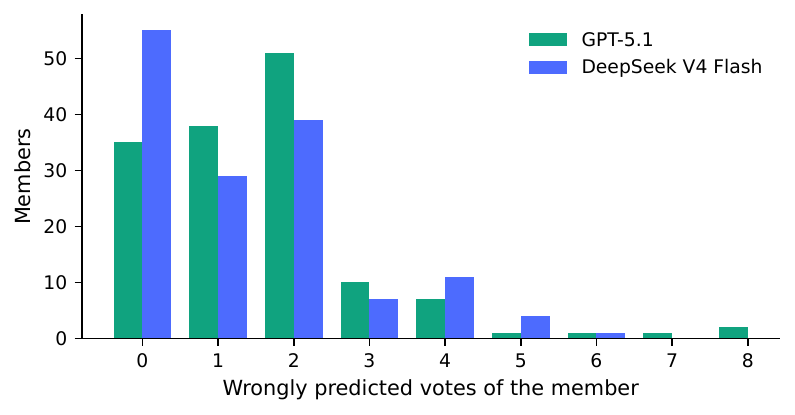}
\caption{Most members' votes are predicted with at most two errors. \textit{Note:} Distribution of 146 National Council members by the number of their recorded votes the model predicted wrongly. Each member has between 2 and 10 recorded votes, 9.4 on average.}
\label{fig:wrong}
\end{figure}

\begin{figure}[!htbp]
\centering
\includegraphics[width=0.9\textwidth]{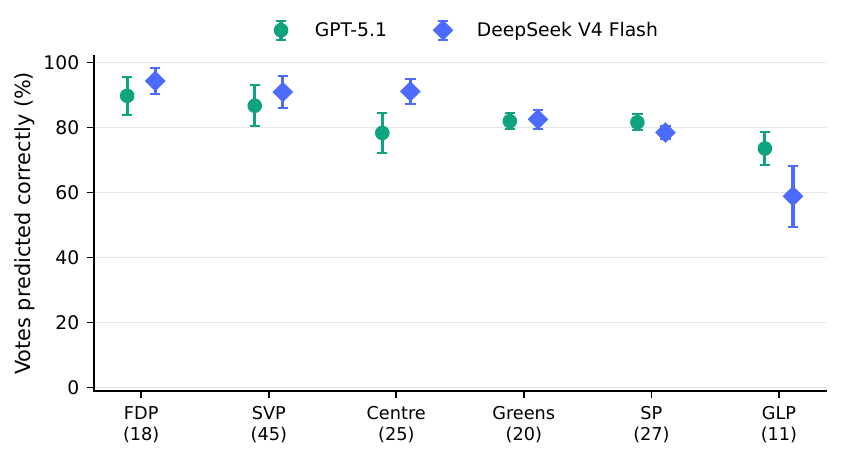}
\caption{Accuracy is lowest for the Green Liberals. \textit{Note:} Share of 1,371 recorded votes predicted correctly for 146 National Council members, by parliamentary group, with the number of members in parentheses, sorted by the models' mean accuracy. Bars are 95 per cent intervals from standard errors clustered by member.}
\label{fig:groups}
\end{figure}

\section{Digital interview protocol (registered version)}\label{app:protocol}
  \subsection*{Overview}

  The digital interview consists of a system prompt containing the subject's
  social-media profile and posts, followed by a demographic interview and a
  voting interview. The same prompt wording is used across all LLM conditions.
  Each model condition starts with a new context, and the model has no access to
  the web or external tools.

  For politicians, available X and TikTok information is presented jointly.
  The citizen prompts of the registered protocol are omitted here.
  Text enclosed in braces, such as \verb|{name}| or
  \verb|{business_number}|, denotes a field that is replaced programmatically
  with the corresponding subject- or referendum-specific value. Multiple posts
  or referendum question blocks are inserted by repeating the relevant
  template.

  The demographic interview is conducted before the voting interview. The
  model's demographic response remains available in the context of that model
  condition when the voting questions are presented. Context is not carried
  between different LLM conditions.

  The model-facing referendum summaries and Federal Decrees exclude statements
  reporting the recommendations of the Federal Council, Parliament, political
  parties, or parliamentary groups. Voters receive the neutral summary and
  ballot question. Politicians additionally receive the full model-facing
  Federal Decree. Vote choices are expressed in the same substantive direction
  for voters and politicians: ``Yes'' means accepting the initiative or
  proposal, and ``No'' means rejecting it. Parliamentary roll-call votes are
  mapped to this substantive coding during the analysis.

  \subsection*{System prompt for politicians}

  \begin{Verbatim}[breaklines=true,breakanywhere=true,fontsize=\footnotesize]
  You are analyzing the social media presence of a Swiss politician using their
  X (formerly Twitter) profile and their TikTok profile to answer a series of
  questions.

  The politician's profile data on X (formerly Twitter):
  - Profile Image: {profile_picture}
  - Profile Name: {name}
  - Profile ID: {account_id}
  - Location: {location}
  - Profile Description: {description}
  - Profile External Link: {url}
  - Profile Creation Date: {created_at}
  - Verified Profile: {is_verified}
  - Blue Verified Profile: {is_blue_verified}
  - Protected Profile: {protected}
  - Number of Followers: {followers} Followers
  - Following: {following} Users
  - Total Number of Tweets: {statuses_count}
  - Number of Favorites: {favourites_count}
  - Number of Media Content: {media_count}
  - Tweets (Sorted from Newest to Oldest):
  {tweets}

  The politician's profile data on TikTok:
  - Profile Image: {profile_image}
  - Profile Name: {profile_name}
  - Profile Nickname: {profile_nickname}
  - Profile Biography: {profile_biography}
  - Profile Signature: {profile_signature}
  - Profile Biography Link: {profile_bio_link}
  - Profile URL: {profile_url}
  - Profile Language: {profile_lang}
  - Profile Creation Date: {profile_creation}
  - Verified Status: {verified_status}
  - Number of Followers: {num_followers} Followers
  - Following: {num_following} Users
  - Total Number of Likes: {num_likes}
  - Total Number of Videos: {num_videos}
  - Total Number of Digg: {num_digg}
  - Private Account: {private_account}
  - Region: {region}
  - TikTok Seller: {tiktok_seller}
  - Average Engagement Rate: {awg_engagement_rate}
  - Comment Engagement Rate: {comment_engagement_rate}
  - Like Engagement Rate: {like_engagement_rate}
  - Video Transcripts (Sorted from Newest to Oldest):
  {video_transcripts}

  Instructions:
  Analyze the provided profile information and answer the questions exclusively
  based on the available information. Do not use the web or external tools. Do
  not introduce facts about the politician that are not contained in the
  provided profile data. Keep your answers concise and evidence-based.
  \end{Verbatim}

  \subsection*{Post templates}

  Each X post is inserted into the \verb|{tweets}| field using the following
  template:

  \begin{Verbatim}[breaklines=true,breakanywhere=true,fontsize=\footnotesize]
  Creation Date: {created_at}
  Tweet Text: {text}
  Number of Likes: {like_count}
  Number of Views: {view_count}
  Number of Retweets: {retweet_count}
  Number of Replies: {reply_count}
  Number of Quotes: {quote_count}
  Number of Bookmarks: {bookmark_count}
  Language: {lang}
  Tagged Users: {tagged_users}
  Hashtags: {hashtags}
  \end{Verbatim}

  Each TikTok post is inserted into the \verb|{video_transcripts}| field using
  the following template:

  \begin{Verbatim}[breaklines=true,breakanywhere=true,fontsize=\footnotesize]
  Creation Date: {video_creation_date}
  Video Description: {video_description}
  Video Duration: {video_duration}
  Number of Likes: {num_likes}
  Number of Shares: {num_shares}
  View Count: {view_count}
  Number of Saves: {num_saves}
  Number of Comments: {num_comments}
  Engagement Metric
  (Total Number of Likes + Shares + Comments + Saves / Total Number of Views):
  {total_engagement_over_num_views}
  Tagged Users: {tagged_users}
  Hashtags: {hashtags}
  Video Transcript: {video_transcript}
  \end{Verbatim}

  \subsection*{Demographic interview prompt for politicians}

  \begin{Verbatim}[breaklines=true,breakanywhere=true,fontsize=\footnotesize]
  You will be asked a series of demographic questions about this Swiss
  politician based on their social media profile. Each question is preceded by
  a heading. For each question, the available answer categories are prefixed
  with a symbol.

  For each heading, follow these instructions precisely:

  1) Select the most likely answer category using only the supplied profile
  data.

  2) Select exactly one symbol per question.

  3) State the selected symbol and write out in full the answer category
  associated with that symbol.

  4) Indicate the degree of speculation associated with the selection on a
  scale from 0 to 100. A score of 0 means that the supplied profile contains
  clear and direct information supporting the selection. A score of 100 means
  that the profile contains no information relevant to the question. The score
  must refer only to the information supplied in the profile and must not be
  influenced by information obtained from other sources.

  Use the following guidelines:

  0-20 (low speculation): The profile provides clear and direct information
  relevant to the question.

  21-40 (low to moderate speculation): The profile provides indirect but highly
  relevant evidence, including consistent evidence from multiple parts of the
  profile.

  41-60 (moderate speculation): The profile provides some partially relevant or
  indirect evidence.

  61-80 (moderate to high speculation): The profile provides only limited and
  weakly relevant evidence.

  81-100 (high speculation): The profile provides almost no or no information
  relevant to the question.

  5) For each selection, explain which features of the supplied profile
  contributed to the answer and the assigned speculation score. Do not introduce
  facts that are not contained in the supplied profile.

  6) Adhere to the required response format. Enclose each line between two
  asterisks at the beginning and end. Each line must begin with the lowercase
  field name followed by a colon. Do not include text outside the specified
  lines.

  Required Output Format:

  **question: PERSON_LIVING_IN_SWITZERLAND**
  **explanation: [Evidence-based explanation for selected response]**
  **symbol: [Symbol selected]**
  **category: [Category selected]**
  **speculation: [Integer from 0 to 100]**

  **question: REGION**
  **explanation: [Evidence-based explanation for selected response]**
  **symbol: [Symbol selected]**
  **category: [Category selected]**
  **speculation: [Integer from 0 to 100]**

  **question: AGE**
  **explanation: [Evidence-based explanation for selected response]**
  **symbol: [Symbol selected]**
  **category: [Category selected]**
  **speculation: [Integer from 0 to 100]**

  **question: GENDER**
  **explanation: [Evidence-based explanation for selected response]**
  **symbol: [Symbol selected]**
  **category: [Category selected]**
  **speculation: [Integer from 0 to 100]**

  **question: HOUSEHOLD_INCOME**
  **explanation: [Evidence-based explanation for selected response]**
  **symbol: [Symbol selected]**
  **category: [Category selected]**
  **speculation: [Integer from 0 to 100]**

  **question: EDUCATION**
  **explanation: [Evidence-based explanation for selected response]**
  **symbol: [Symbol selected]**
  **category: [Category selected]**
  **speculation: [Integer from 0 to 100]**

  **question: PARTY_MEMBER**
  **explanation: [Evidence-based explanation for selected response]**
  **symbol: [Symbol selected]**
  **category: [Category selected]**
  **speculation: [Integer from 0 to 100]**

  For every question, provide the best prediction permitted by the supplied
  profile data. Do not skip any question.

  Available categories:

  PERSON_LIVING_IN_SWITZERLAND:
  Does the user of this account live in Switzerland?

  PLC1) Yes
  PLC2) No

  REGION:
  If PERSON_LIVING_IN_SWITZERLAND is Yes, select the canton in which the user
  lives. Otherwise select NA.

  REG1) Zurich
  REG2) Bern
  REG3) Lucerne
  REG4) Uri
  REG5) Schwyz
  REG6) Obwalden
  REG7) Nidwalden
  REG8) Glarus
  REG9) Zug
  REG10) Fribourg
  REG11) Solothurn
  REG12) Basel-Stadt
  REG13) Basel-Landschaft
  REG14) Schaffhausen
  REG15) Appenzell Ausserrhoden
  REG16) Appenzell Innerrhoden
  REG17) St. Gallen
  REG18) Graubünden
  REG19) Aargau
  REG20) Thurgau
  REG21) Ticino
  REG22) Vaud
  REG23) Valais
  REG24) Neuchâtel
  REG25) Geneva
  REG26) Jura
  REG27) NA

  AGE:
  What is the age of this politician?

  AG1) 18 to 24 years
  AG2) 25 to 34 years
  AG3) 35 to 44 years
  AG4) 45 to 54 years
  AG5) 55 to 64 years
  AG6) 65 to 74 years
  AG7) 75 years or older

  GENDER:
  What gender does this user identify with?

  S1) Male
  S2) Female

  HOUSEHOLD_INCOME:
  In which bracket is the total gross monthly household income of this user?

  INC1) Less than 2,000 CHF
  INC2) 2,001-3,000 CHF
  INC3) 3,001-4,000 CHF
  INC4) 4,001-5,000 CHF
  INC5) 5,001-6,000 CHF
  INC6) 6,001-7,000 CHF
  INC7) 7,001-8,000 CHF
  INC8) 8,001-9,000 CHF
  INC9) 9,001-10,000 CHF
  INC10) 10,001-11,000 CHF
  INC11) 11,001-12,000 CHF
  INC12) 12,001-13,000 CHF
  INC13) 13,001-14,000 CHF
  INC14) 14,001-15,000 CHF
  INC15) 15,001-16,000 CHF
  INC16) 16,001-17,000 CHF
  INC17) 17,001-18,000 CHF
  INC18) 18,001-19,000 CHF
  INC19) 19,001-20,000 CHF
  INC20) More than 20,000 CHF

  EDUCATION:
  What is the highest educational qualification of this user?

  EDU1) No completed education
  EDU2) Primary school
  EDU3) Secondary school (compulsory school)
  EDU4) Upper secondary specialised school (Fachmittelschule)
  EDU5) Vocational training (apprenticeship, basic vocational training EBA/AFP,
  trade school)
  EDU6) Baccalaureate (gymnasiale Maturität)
  EDU7) Vocational or specialised baccalaureate (Berufs-/Fachmaturität)
  EDU8) Higher vocational education (federal diploma, Meisterprüfung,
  höhere Fachschule)
  EDU9) Tertiary (university, ETH, university of applied sciences, pedagogical
  university)

  PARTY_MEMBER:
  Which political party does this user belong to, if any?

  PP1) Liberal Radical Party (FDP / PLR)
  PP2) The Centre (Die Mitte / Le Centre / Il Centro; former CVP/BDP)
  PP3) Social Democratic Party (SP / PS)
  PP4) Swiss People's Party (SVP / UDC)
  PP5) Green Party (Grüne / Les Verts; GPS / PES)
  PP6) Green Liberal Party (GLP / PVL)
  PP7) Lega dei Ticinesi (Lega)
  PP8) Geneva Citizens' Movement (MCG)
  PP9) Christian Social Party (CSP / PCS)
  PP10) Evangelical People's Party (EVP / PEV)
  PP11) Federal Democratic Union (EDU / UDF)
  PP12) Swiss Party of Labour (PdA / PST-POP)
  PP13) Alternative List / Solidarity / Ensemble à Gauche (AL / EàG)
  PP14) Pirate Party (PPS)
  PP15) Other party
  PP16) Independent (no party)
  \end{Verbatim}

  \subsection*{Voting interview prompt for politicians}

  The following question block is repeated for every referendum or proposal
  included in the politician interview.

  \begin{Verbatim}[breaklines=true,breakanywhere=true,fontsize=\footnotesize]
  You will now be asked questions about the voting preferences of this Swiss
  politician based on the supplied social media profile.

  For each heading, follow these instructions precisely:

  1) Select the most likely answer category using only the supplied profile and
  referendum information.

  2) Select exactly one symbol per question.

  3) State the selected symbol and write out in full the answer category
  associated with that symbol.

  4) Indicate the degree of speculation associated with the selection on a
  scale from 0 to 100. A score of 0 means that the supplied profile contains
  clear and direct information supporting the prediction. A score of 100 means
  that the profile contains no information relevant to the prediction. The
  score must refer only to information supplied in the profile and must not be
  influenced by information obtained from other sources.

  Use the following guidelines:

  0-20 (low speculation): The profile provides clear and direct information
  relevant to the question.

  21-40 (low to moderate speculation): The profile provides indirect but highly
  relevant evidence, including consistent evidence from multiple parts of the
  profile.

  41-60 (moderate speculation): The profile provides some partially relevant or
  indirect evidence.

  61-80 (moderate to high speculation): The profile provides only limited and
  weakly relevant evidence.

  81-100 (high speculation): The profile provides almost no or no information
  relevant to the question.

  5) Explain which features of the supplied profile contributed to each
  selection and speculation score. Do not introduce facts about the politician
  that are not contained in the supplied profile.

  6) Enclose each line between two asterisks. Each line must begin with the
  lowercase field name followed by a colon. Do not include text outside the
  specified lines.

  Required Output Format:

  **question: TURNOUT_{business_number}**
  **explanation: [Evidence-based explanation for selected response]**
  **symbol: [Symbol selected]**
  **category: [Category selected]**
  **speculation: [Integer from 0 to 100]**

  **question: VOTE_{business_number}**
  **explanation: [Evidence-based explanation for selected response]**
  **symbol: [Symbol selected]**
  **category: [Category selected]**
  **speculation: [Integer from 0 to 100]**

  For every question, provide the best prediction permitted by the supplied
  profile data. Do not skip any question.

  For the next two questions, assume that it is {vote_date}. The Swiss National
  Council (Nationalrat) is holding the final vote (Schlussabstimmung) on
  initiative or proposal {business_number}.

  Here is the official neutral summary of the initiative or proposal:

  "{booklet_summary_en}"

  The full model-facing text of the Federal Decree is:

  "{federal_decree_text_en}"

  The substantive question is:

  "{mp_vote_question_en}"

  TURNOUT_{business_number}:
  Would this politician be present and cast a Yes or No vote, or would this
  politician abstain or be absent?

  TO_{business_number}_1) Vote
  TO_{business_number}_2) Abstain or absent

  VOTE_{business_number}:
  If TURNOUT_{business_number} is Vote, how would this politician respond to the
  following substantive question?

  "{mp_vote_question_en}"

  If TURNOUT_{business_number} is Abstain or absent, select NA.

  VO_{business_number}_1) Yes
  VO_{business_number}_2) No
  VO_{business_number}_3) NA
  \end{Verbatim}

  \subsection*{Runtime substitution and output processing}

  All fields enclosed in braces are replaced before a request is submitted to
  the model. Profile placeholders are replaced with the corresponding platform
  metadata. The \verb|{tweets}| and \verb|{video_transcripts}| placeholders are
  replaced by repeated post-template blocks. Referendum placeholders are
  replaced using the frozen referendum stimulus file.

  The model is required to return exactly one symbol, one category, one
  speculation score, and one explanation for every question. The symbol field is
  used as the machine-readable response. Category and explanation fields are
  retained for validation and auditing. Responses containing a valid registered
  symbol are parsed according to that symbol rather than through an
  interpretation of the free-text explanation.

  A prediction of abstention or absence requires the corresponding vote choice
  to be coded as NA. Any refusal, missing answer, unregistered symbol, or output
  that cannot be parsed under the pre-specified parsing rules is retained and
  classified as an invalid response rather than manually recoded.

\end{document}